\documentclass[aps,prd,reprint,groupedaddress,nofootinbib,amsmath,amssymb,longbibliography,floatfix]{revtex4-2}
\usepackage[T1]{fontenc}
\usepackage[utf8]{inputenc}

\usepackage{mathrsfs,mathtools,bm,graphicx,booktabs}
\usepackage[nopatch=footnote]{microtype}

\usepackage[colorlinks=true,linkcolor=blue,citecolor=blue,urlcolor=blue,hyperfootnotes=false]{hyperref}
\usepackage{orcidlink}

\allowdisplaybreaks
\hypersetup{pdftitle={Metric Momenta and Vacuum Integrability on Finite Null Slabs},
            pdfauthor={Yingnan Xu and Shuangshuang Chu}}

\newcommand{\ee}{\mathrm e}
\newcommand{\calC}{\mathcal C}
\newcommand{\scrI}{\mathscr I}
\newcommand{\dd}{\mathrm d}
\newcommand{\Dhat}{\widehat D}
\newcommand{\Deltahat}{\widehat\Delta}
\newcommand{\BondiBeta}{\beta_{\rm B}}
\newcommand{\BondiF}{F_{\rm B}}
\newcommand{\BondiU}{U_{\rm B}}
\newcommand{\NB}{\mathsf N}
\newcommand{\Nphys}{\mathcal N}
\newcommand{\Geroch}{\mathcal G}
\newcommand{\Energy}{\mathcal E}
\newcommand{\Pbar}{\overline P}
\newcommand{\Lie}{\mathcal L}
\newcommand{\GR}{G_4}

\newcommand{\TF}{\mathrm{TF}}
\newcommand{\Jphi}{\mathscr A_{\phi}}
\newcommand{\PiPhi}{\Pi_{\phi}}
\newcommand{\sphere}{S^{2}}
\newcommand{\qtilde}{\widetilde q}
\newcommand{\Kmetric}{\mathcal K}
\newcommand{\Pmetric}{\mathbb P}

\newcommand{\RC}{R_c}
\newcommand{\QA}{\mathcal B_A}
\newcommand{\sphint}{\int dA_\gamma\,}

\newcommand{\ShapeHessian}[4]{%
 \begin{aligned}
  &#1\\
  &\quad=#2\left[\begin{aligned}
  &#3\\
  &+#4
  \end{aligned}\right].
 \end{aligned}}

\begin{document}
\title{Metric Momenta and Vacuum Integrability on Finite Null Slabs}
\author{Yingnan Xu\,\orcidlink{0009-0005-8296-0850}}
\email[Corresponding author: ]{yingnanx@mail.smu.edu}
\affiliation{Zhongtai Securities Institute for Financial Studies,\\Shandong University, Jinan, Shandong 250014, China}
\affiliation{Department of Physics, Southern Methodist University, Dallas, Texas 75206, USA}
\author{Shuangshuang Chu\,\orcidlink{0009-0004-4396-582X}}
\email{shuangshchu@gmail.com}
\affiliation{School of Statistics, Dongbei University of Finance and Economics, Dalian, Liaoning 116025, China}

\begin{abstract}
The momentum conjugate to the celestial metric on a finite interval of null infinity retains information about when gravitational radiation was emitted. We separate the cut terms in the renormalized Weyl--BMS potential from the known first moment of the energy flux. We then construct smooth histories with identical leading Bondi fields near both cuts, equal energy per solid angle and vanishing moments of the News tensor through any prescribed finite order. Their energy centroid can be any smooth function strictly between the cuts. Changes of the centroid pair with independent variations of the conformal factor through a two-form of infinite rank, even at fixed area and center. A corner built from the matched fields cannot cancel this pairing. Adjusting the waveform along with the metric can. For nonzero displacement memory we give sharp bounds on the centroid and realize their interior at prescribed final angular-momentum aspect. In Minkowski frames with zero shear at the time origin, the metric curl on constant cuts is a difference of Barnich--Troessaert kernels. We determine which cut geometries admit cancellation by a shear corner and give a local correction for moving cuts. These statements concern the leading asymptotic constraints before further gauge reduction.
\end{abstract}
\maketitle

\section{Introduction}\label{sec:intro}

Can one infer the momentum conjugate to the celestial metric from the gravitational field on two cuts of null infinity? Consider two bursts that radiate the same energy in every direction and leave no displacement memory. The earlier burst lowers the Bondi mass sooner, changing the mass integrated over the interval. A metric variation can detect this change. Yet the angular gradient of the integrated mass also enters the final angular-momentum aspect. If that aspect recorded all the timing information, the metric response might still be determined by data on the cuts.

The issue arises when the area of a cut is allowed to vary. The Bondi--Sachs expansion~\mbox{\cite{Bondi:1962px,Sachs:1962wk,Madler:2016xju}} and its asymptotic symmetries~\cite{Sachs:1962} identify the fields on the cuts. The spin-coefficient formalism~\mbox{\cite{Newman:1961qr,Newman:1962cia}} and characteristic evolution~\cite{Winicour:2008vpn} give complementary descriptions of radiation between them. Conformal completion separates radiation from the choice of frame~\mbox{\cite{Penrose:1962ij,Penrose:1965am,Geroch:1977big}}. At fixed celestial metric the shear and News supply the radiative symplectic form~\cite{Ashtekar:1981bq} used in asymptotic quantization~\mbox{\cite{Ashtekar:1981sf,Ashtekar:1987tt}} and in relating local fluxes to charges~\cite{Ashtekar:2024stm}. For the Weyl extension of the Bondi--Metzner--Sachs group (BMSW), Freidel, Oliveri, Pranzetti and Speziale identified additional momenta for the area and the conformal class of the cut metric~\cite{Freidel:2021fxf}.

A first moment of the squared News already appears in the area momentum of Sudhakar and Suthar, who imposed vanishing Weyl flux in a model with gauged Weyl symmetry~\cite{Sudhakar:2023uan}. Campiglia and Sudhakar studied the reduced brackets for a dynamical metric at fixed determinant~\cite{Campiglia:2024pbn}. Here we retain the area variation, the initial mass and both finite cuts. The finite terms matter even in flat spacetime. A nonround conformal frame can give a time-dependent Bondi shear with vanishing physical News~\mbox{\cite{Compere:2018ylh,FlanaganNichols:2024NonlinearBMSW,Nguyen:2022nmq,Hartong:2026GeometryRadiation}}.

The key distinction for radiation is between a moment of the News tensor and a moment of its square. The first tensor moment obeys a balance law involving the angular flux and a time integral of the mass loss~\mbox{\cite{Grant:2021hga,Siddhant:2024nft,Siddhant:2026vhq}}. That law constrains a proposed history. It leaves a realizability question because the same shear must produce every flux in the equation. We construct histories that agree in shear, mass and angular-momentum aspect near both cuts, with fixed fluence and vanishing first tensor moment. Varying the pulse shapes over the sphere produces an angular flux that compensates the mass gradient. Every smooth energy centroid strictly between the two cuts is possible, including a centroid with a dipole. The construction works even if all polynomial moments of the News through any prescribed finite order are required to vanish. With nonzero displacement memory we derive sharp bounds. We show that every smooth centroid strictly inside these bounds remains attainable for prescribed final angular-momentum aspect if gradients of the radiation are unrestricted.

For each chosen background metric these histories give a test of integrability. Changing the emission time while preserving the cut fields has a nonzero symplectic pairing with an independent change of the conformal factor. Every two-form constructed solely from the matched cut fields vanishes on this pair. The result depends on the choice of metric variation. We calculate how the pairing changes when the waveform is adjusted along with the metric to maintain the matching conditions.

The vacuum provides a second test. On the Minkowski section with zero shear at $u=0$, the curl on constant cuts reduces to the difference of two evaluations of the Barnich--Troessaert supertranslation kernel~\cite{Barnich:2011mi}. For the original potential this curl has infinite rank at nonconstant curvature when the cuts are asymmetric about the time origin. A member of the shear corner family of Freidel et al.~\cite{Freidel:2021fxf} cancels it. When the cuts have angular structure, the difference of their squared retarded times controls a further obstruction.

The curl studied here evaluates the symplectic form on variations which need not generate asymptotic symmetries. The distinction matters because Hamiltonian surface terms and covariant charges depend on the allowed boundary variations~\mbox{\cite{Regge:1974zd,Crnkovic:1986ex,Lee:1990nz,Wald:1999wa,Barnich:2001jy,Barnich:2007bf}}. Extensions of BMS, charges at null boundaries and matching at spatial infinity each require a choice of symmetry parameters~\mbox{\cite{Barnich:2010eb,Barnich:2010ojg,Chandrasekaran:2018aop,Prabhu:2019fsp}}. Boundary conditions can affect the charge algebra, as in three-dimensional gravity~\cite{Brown:1986nw}. At null infinity, soft anomalies and corner improvements affect how one separates charge from flux~\mbox{\cite{Odak:2022vfp,RignonBret:2024,Rignon-Bret:2024mef}}. A centerless charge algebra is thus compatible with a nonzero curl of the metric momentum.

The remainder of the paper is organized as follows. Section~\ref{sec:geometry} specifies the fields held fixed in a metric variation. Section~\ref{sec:identity} derives the momentum from the mass equation. Section~\ref{sec:timing} bounds the energy centroid, constructs the histories and computes their symplectic pairing. Section~\ref{sec:vacuum} tests integrability in Minkowski and Schwarzschild spacetimes. Section~\ref{sec:moving} treats angle-dependent cuts and changes of clock. Section~\ref{sec:characteristic} solves the inverse memory problem for prescribed profiles. Section~\ref{sec:sakharov} applies the results to boundary actions. Section~\ref{sec:discussion} discusses the remaining conditions for a reduction to physical observables.

\section{Metric variations on a finite interval of null infinity}\label{sec:geometry}

The slab is a portion of future null infinity $\scrI^+$ between two cuts. The radial limit has already been taken. At finite radius the area and shear of a null hypersurface obey intrinsic evolution equations~\mbox{\cite{HopfmullerFreidel:2017,HopfmullerFreidel:2018,CiambelliFreidelLeigh:2026NullPhaseSpace}}. Taking their asymptotic limit requires a choice of symplectic potential~\mbox{\cite{Ciambelli:2025anh,Adamo:2026wyb}}. Subleading fields and finite-boundary data can carry information additional to the leading Bondi aspects~\mbox{\cite{RuzziconiZwikel:2026NullPhaseSpace,DeSimone:2026FiniteNull}}. This distinction limits what one can infer from spherical causal diamonds or from identifications of infrared modes in restricted radiative sectors~\mbox{\cite{BubEtAl:2025CausalDiamond,CiambelliHeZurek:2026CausalDiamonds,Ciambelli:2026finite}}. Bulk supertranslations and memory on finite screens also depend on the bulk or screen geometry~\mbox{\cite{Mao:2025BulkSupertranslations,DiazEtAl:2026FiniteScreenMemory}}. Our question concerns the information retained after restricting to the leading fields at $\scrI^+$.

Comparing emission times requires a prescription for the clock. In the terminology of non-Lorentzian limits, the relevant structure is Carrollian~\mbox{\cite{Levy-Leblond:1965dsc,SenGupta:1966qer,Duval:2014uoa,Bergshoeff:2022eog,Figueroa-OFarrill:2022nui}}, distinct from the large-speed expansion underlying Newton--Cartan gravity~\cite{Hartong:2022lsy}. The conformal Carroll description of null infinity relates a rescaling of the sphere metric to a change of parameter along its generators~\mbox{\cite{Duval:2014uva,Hartong:2015xda,Ciambelli:2019lap,Herfray:2021qmp,Ciambelli:2025unn,Ruzziconi:2026bix}}. In a time-dependent conformal frame the same BMSW group admits a more general action on retarded time~\cite{Rignon-Bret:2026ysn}. We keep the sphere metric independent of time so that a variation at fixed Bondi time can be compared directly with one at fixed clock reading.

The fields held fixed also determine which currents one measures. Examples include three-dimensional flat gravity, Carrollian fluids and black hole horizons~\mbox{\cite{Hartong:2015usd,Ciambelli:2018wre,Donnay:2019jiz}}. Field theories with BMS or conformal Carroll symmetry and their anomalies~\mbox{\cite{Bagchi:2012cy,Bagchi:2019xfx,Bagchi:2019clu,Bagchi:2021gai}} offer related descriptions in terms of stress tensors, scattering currents and flux laws~\mbox{\cite{Dutta:2022vkg,Bagchi:2024gnn,Ruzziconi:2024kzo,Fiorucci:2025twa}}. In gravity, partial Bondi gauge and leaky boundary conditions allow extra canonical pairs~\mbox{\cite{Geiller:2022vto,Geiller:2024amx,McNeesZwikel:2025LeakyBoundaries}}. A change of corner potential can change the symplectic form~\cite{Freidel:2020xyx}. To compare with the stress and News responses obtained by varying a gravitational action~\mbox{\cite{HartongEtAl:2025BoundaryEMT,Hartong:2026emn}}, we must therefore specify the potential, the cut embeddings and the transport of the shear.

The information lost by integrating the radiation can also be expressed in frequency space. Low-energy relations for photon emission~\mbox{\cite{Low:1958,Burnett:1967km}}, graviton scattering from scalar targets~\cite{Gross:1968in} and soft graviton emission~\mbox{\cite{Weinberg:1965nx,Cachazo:2014fwa}} select particular orders of a frequency expansion. In gravity the leading Ward identity connects supertranslations, soft emission and displacement memory~\mbox{\cite{Strominger:2013jfa,He:2014laa,Strominger:2014pwa,Strominger:2017zoo}}. Subleading orders probe further angular symmetries~\mbox{\cite{Campiglia:2014yka,Campiglia:2015yka,Campiglia:2016efb}}. A time-weighted energy flux enters boost balance~\mbox{\cite{Nichols:2018qac,Compere:2019gft}}. Waveform calculations likewise distinguish oscillatory radiation from the displacement memory~\cite{Zosso:2026xbp}. For a finite interval the first two coefficients of the Fourier transform of the News are its integral and, up to the Fourier convention, its first moment. In Section~\ref{sec:timing} we prescribe the centroid while setting an arbitrarily long finite list of these coefficients to zero.

\subsection{The fields held fixed}\label{subsec:slab}

Consider a portion $\Sigma$ of future null infinity in four-dimensional vacuum general relativity. Initially its boundaries are the constant Bondi cuts $u_-<u_+$. We use units with the speed of light equal to one, write $L=u_+-u_-$ and set $\kappa_g=(32\pi G_4)^{-1}$. The orientation is $[X]=X(u_+)-X(u_-)$. We ask for the response to a change in the scale of the cut metric at fixed coordinates. Specifying what happens to the radiative field in this variation is essential even in flat spacetime.

In Bondi gauge write the angular metric as $g^{(4)}_{AB}=r^2q_{AB}+r C_{AB}+O(1)$, with \mbox{$q^{AB}C_{AB}=0$}. We take $\partial_u q_{AB}=0$. On the conformal family of interest,
\begin{equation}
\begin{aligned}
 q_{AB}&=\ee^{2\phi(x)}\gamma_{AB},\\
 R[q]&=2\ee^{-2\phi}(1+\Deltahat\phi),
\end{aligned}
\label{eq:slabmetric}
\end{equation}
where $\gamma$ is the unit round metric, $\Dhat$ is its connection and $\Deltahat=-\Dhat^2$ is the nonnegative Laplacian. We write $D$ for the connection of $q$. The measures are $dA_q$ and $dA_\gamma$. All cuts are smooth, closed and unpunctured. Real harmonics have unit $L^2(\gamma)$ norm and eigenvalues $\lambda_\ell=\ell(\ell+1)$. Define the round tracefree Hessian and its adjoint on tracefree tensors by
\begin{equation}
\begin{aligned}
 \mathsf D_{AB}f&=\Dhat_{\langle A}\Dhat_{B\rangle}f,\\
 H(X)&=\Dhat_A\Dhat_B X^{AB}.
\end{aligned}
\label{eq:hess}
\end{equation}
Angular brackets on indices denote the symmetric tracefree part. The unit Ricci curvature of the sphere gives $2H\mathsf D=\mathcal O$ with $\mathcal O=\Deltahat(\Deltahat-2)$. The kernel consists of the four translation harmonics. We write $Q_\ell$ for the projector onto degree $\ell$ and $P=1-Q_0-Q_1$. This kernel matters when we prescribe a dipole in the first moment of the energy flux.

The time derivative of the Bondi shear can be nonzero in Minkowski space. The tracefree part $\Geroch$ of the Geroch tensor removes this frame dependence~\mbox{\cite{Geroch:1977big,Nguyen:2022nmq,FernandezAlvarez:2025,Hartong:2026GeometryRadiation}}. Its divergence and its expression on our family are
\begin{equation}
\begin{aligned}
 D^A\Geroch_{AB}&=\tfrac12D_BR,\\
 \Geroch_{AB}&=2\ee^\phi\mathsf D_{AB}\ee^{-\phi}.
\end{aligned}
\label{eq:gerochconformal}
\end{equation}
To verify the second line, expand the proposed tensor as $2(\Dhat_A\phi\,\Dhat_B\phi-\Dhat_A\Dhat_B\phi)^{\TF}$. In two dimensions the divergence of a tracefree covariant tensor is $\ee^{-2\phi}$ times its round divergence. Commuting the round derivatives gives $\Dhat_B\Deltahat\phi-2(1+\Deltahat\phi)\Dhat_B\phi$ before this rescaling, as required by Eq.~\eqref{eq:slabmetric}. Uniqueness follows from the absence of nonzero regular holomorphic quadratic differentials on the sphere. We use the sign of the physical News for which $\Nphys=\NB+\Geroch$, with $\NB=\partial_u C$. This agrees with the convention $\rho-S$ for the Geroch and pullback Schouten tensors~\cite{Nguyen:2022nmq}. The convention $S-\rho$ reverses the overall News sign~\cite{RignonBret:2024}.

To compare two waveforms in different frames we use tensors with round indices,
\begin{equation}
\begin{aligned}
 v_{AB}&=-\ee^{-\phi}\Geroch_{AB}=-2\mathsf D_{AB}\ee^{-\phi},\\
 \chi_{AB}&=\ee^{-\phi}C_{AB}=c_{AB}+u v_{AB},\\
 n_{AB}&=\partial_u c_{AB}=\ee^{-\phi}\Nphys_{AB}.
\end{aligned}
\label{eq:rawrenrelation}
\end{equation}
An overdot denotes $\partial_u$. A dot between tensors contracts both indices with $\gamma$, so that $X^2=X\cdot X$. Bondi tensors $C,\NB,\Geroch,\Nphys$ with displayed upper indices use $q$. We call $c$ the dressed shear and $n$ the dressed News. The displacement memory in this frame is $\int\Nphys\,\dd u=\ee^\phi[c]$. We call a metric variation \emph{horizontal} when it keeps $c(u,x)$ and the cut coordinates fixed. This operation changes $C$ even for $c=0$. A spacetime Weyl transformation also rescales the retarded time and transports the cuts~\mbox{\cite{Freidel:2021fxf,FlanaganNichols:2024NonlinearBMSW}}. A derivative on a family of solutions must include whatever variation of $c$ that family prescribes.

\subsection{Choice of symplectic potential}\label{sec:symplectic}

We use a primitive of the renormalized BMSW two-form of Freidel, Oliveri, Pranzetti and Speziale~\cite{Freidel:2021fxf}. In the Bondi conventions of that work, the radial functions have leading terms $\BondiF=F-M/r+O(r^{-2})$, $\BondiBeta=\beta/r^2+O(r^{-3})$ and $\BondiU^A=U^A/r^2+O(r^{-3})$. The radial constraints give
\begin{equation}
\begin{aligned}
 F&=R/4,\\
 \beta&=-C_{AB}C^{AB}/32,\\
 U^A&=-D_B C^{AB}/2 .
\end{aligned}
\label{eq:leadingconstraints}
\end{equation}
With $\Energy=M-\tfrac12 D_AU^A$, $\Kmetric_{AB}=FC_{AB}+D_{\langle A}U_{B\rangle}$ and $\qtilde^{AB}=\sqrt q\,q^{AB}$, we choose
\begin{equation}
\begin{aligned}
 \Theta_0={}&\kappa_g\int_\Sigma\dd u\,\dd^2x\,
 \bigl\{\NB_{AB}\delta(\sqrt q\,C^{AB})
 \\&\quad -2\Kmetric_{AB}\delta\qtilde^{AB}
 +4\Energy\,\delta\sqrt q\bigr\}.
\end{aligned}
\label{eq:finiteBrownYorkPotential}
\end{equation}
Here $\delta$ is the exterior derivative on field space and $\Omega_0=\delta\Theta_0$. We have fixed the freedom to add scalar variations by specifying the density in Eq.~\eqref{eq:finiteBrownYorkPotential}. This choice also specifies how to integrate over angle-dependent cuts. Total angular derivatives can contribute there.

The middle term pairs changes of complex structure with a tracefree momentum. It drops out because $\sqrt q\,q^{AB}=\sqrt\gamma\,\gamma^{AB}$ on Eq.~\eqref{eq:slabmetric}. The other two terms both respond to a Weyl variation. Indeed $\sqrt q\,C^{AB}=\sqrt\gamma\,\ee^{-\phi}\chi^{AB}$, which fixes the minus sign in
\begin{equation}
\begin{aligned}
 \Theta_0={}&\kappa_g\int_\Sigma \dd u\,dA_\gamma\,
 \bigl\{\dot\chi\cdot\delta\chi
 \\&\quad +(8\ee^{2\phi}\Energy-\dot\chi\cdot\chi)\delta\phi\bigr\}.
\end{aligned}
\label{eq:rawConformalPotential}
\end{equation}
The last contraction integrates to $[\chi^2]/2$. It is useful to retain its coefficient as a diagnostic of the corner prescription. Define
\begin{equation}
\begin{aligned}
 \alpha_{\calC}&=\kappa_g\int dA_\gamma\,[\chi^2]\,\delta\phi,\\
 \Theta_\eta&=\Theta_0+\eta\alpha_{\calC}.
\end{aligned}
\label{eq:cutoneform}
\end{equation}
Reversing the sign of the $[\chi^2]\delta\phi$ term corresponds to $\eta=1$. Such a change adds $\eta\kappa_g\int dA_\gamma\,\delta[\chi^2]\wedge\delta\phi$ to the two-form, whereas adding $\delta B$ leaves it invariant.

The normalization of $\eta$ can be fixed by comparison with the boundary Lagrangians of Freidel et al.~\cite{Freidel:2021fxf}. In their convention the local potential changes by $\delta\ell-\dd\vartheta$ and the slab potential carries a minus sign relative to the integral of the local current. On a fixed slab the change is therefore $[\int\vartheta]-\delta\int_\Sigma\ell$. The unit-coefficient corner restricts to
\begin{equation}
\begin{aligned}
 \frac{1}{64\pi G_4}\left[\int dA_q\,C^{AB}\delta C_{AB}\right]
 &=\tfrac12\alpha_{\calC}
 \\&\quad +\tfrac{\kappa_g}{4}\delta\int dA_\gamma[\chi^2].
\end{aligned}
\label{eq:fopsCorner}
\end{equation}
This follows from $dA_q C^{AB}\delta C_{AB}=dA_\gamma(\chi\cdot\delta\chi+\chi^2\delta\phi)$. Thus their parameter $\alpha$ gives $\eta=\alpha/2$ modulo an exact variation. A charge prescription would also have to specify the boundary Lagrangian, orientation and flux split~\mbox{\cite{Odak:2022vfp,McNeesZwikel:2025LeakyBoundaries}}. We will determine which coefficient makes a given vacuum family isotropic, meaning that the two-form vanishes on all pairs of its tangents.

\section{The scale momentum from the mass constraint}\label{sec:identity}

\subsection{The angular term in the mass equation}\label{subsec:physicalmassconstraint}

The area term in Eq.~\eqref{eq:rawConformalPotential} samples the entire mass history. To find how much of this history can be inferred from the cuts, consider the improved mass aspect
\begin{equation}
 M_{\rm H}=M-\tfrac18 C_{AB}\Geroch^{AB}.
 \label{eq:MH}
\end{equation}
This is the mass aspect in the Geroch supermomentum on constant Bondi cuts~\mbox{\cite{Geroch:1977big,RignonBret:2024}}. It differs from the covariant aspect $M_{\rm cov}=M+C_{AB}\NB^{AB}/8$ by $-C_{AB}\Nphys^{AB}/8$. The distinction matters on cuts that intersect radiation.

Two angular integrations by parts will be needed. For a source tangent $h=\delta\phi$, Eq.~\eqref{eq:rawrenrelation} gives $\delta v=2\mathsf D(\ee^{-\phi}h)$. Thus the adjoint of the variation of $v$ is
\begin{equation}
\begin{aligned}
 \int dA_\gamma X\cdot\delta v&=\int dA_\gamma\,\Jphi[X]h,\\
 \Jphi[X]&=2\ee^{-\phi}H(X).
\end{aligned}
\label{eq:Jdefinition}
\end{equation}
In particular the two derivatives in $H$ act only on $X$. The same adjoint appears when the mass equation is expressed in round variables. For $W^{AB}=\ee^{-3\phi}X^{AB}$, the difference of the two sphere connections gives
\begin{equation}
\begin{gathered}
 D_BW^{AB}=\ee^{-3\phi}(\Dhat_BX^{AB}+X^{AB}\Dhat_B\phi),\\
 \ee^{2\phi}(2D_AD_BW^{AB}+\Geroch_{AB}W^{AB})=\Jphi[X].
\end{gathered}
\label{eq:conformalAdjointMassIdentity}
\end{equation}
Taking the second divergence cancels the first derivatives of $X$ multiplying $\Dhat\phi$. The two remaining terms in $\Dhat_A\Dhat_B\phi$ and $\Dhat_A\phi\,\Dhat_B\phi$ cancel against $\Geroch$. Applying this identity to $\chi$ explains why the divergence in $\Energy$ must be retained,
\begin{equation}
 8\ee^{2\phi}\Energy=8\ee^{2\phi}M_{\rm H}+\Jphi[\chi].
 \label{eq:Eidentity}
\end{equation}

In the same conventions the vacuum Bondi constraint reads~\cite{Freidel:2021fxf}
\begin{equation}
 \partial_u M=\tfrac14 D_AD_B\NB^{AB}
 +\tfrac18 D^2 R-\tfrac18\NB_{AB}\NB^{AB}.
 \label{eq:massequation}
\end{equation}
Insert $\NB=\Nphys-\Geroch$ and differentiate Eq.~\eqref{eq:MH}. The double divergence of $\Geroch$ removes the curvature term. The terms quadratic in $\Geroch$ cancel, leaving
\begin{equation*}
8\dot M_{\rm H}=2D_AD_B\Nphys^{AB}+\Geroch_{AB}\Nphys^{AB}
 -\Nphys_{AB}\Nphys^{AB}.
\end{equation*}
Eq.~\eqref{eq:conformalAdjointMassIdentity} now gives the local balance law
\begin{equation}
 8\ee^{2\phi}\dot M_{\rm H}=\Jphi[n]-n^2 .
 \label{eq:nonroundDressedMassEquation}
\end{equation}
A matter contribution $\mathscr S_M$ added to the right side of Eq.~\eqref{eq:massequation} would add $8\ee^{2\phi}\mathscr S_M$ here. We work in vacuum unless this term is displayed. These equations constrain asymptotic data. They leave the initial mass and angular-momentum aspects as state data and do not establish an interior solution with prescribed scattering states.

\subsection{Separation into cut data and a first moment}\label{subsec:renpullback}

The angular operator in Eq.~\eqref{eq:Eidentity} also controls the change from Bondi shear to physical radiation. Indeed,
\begin{equation}
\dot\chi\cdot\delta\chi
 =n\cdot\delta c+\delta(v\cdot\chi)+(un-\chi)\cdot\delta v .
\label{eq:product}
\end{equation}
On constant cuts one can use Eq.~\eqref{eq:Jdefinition} at each time. The term $-\chi\cdot\delta v$ then cancels the $\Jphi[\chi]$ part of the energy. The coefficient left from $u n\cdot\delta v$ is $u\Jphi[n]$. By Eq.~\eqref{eq:nonroundDressedMassEquation},
\begin{equation*}
 8\ee^{2\phi}M_{\rm H}+u\Jphi[n]
 =8\ee^{2\phi}\partial_u(uM_{\rm H})+u n^2 .
\end{equation*}
The time weight therefore follows from combining the variation of the vacuum shear with the mass constraint.

Define the radiative potential $\Theta_{\rm rad}=\kappa_g\int_\Sigma\dd u\,dA_\gamma\, n\cdot\delta c$ and the scalar $B_\Sigma=\kappa_g\int_\Sigma\dd u\,dA_\gamma\,v\cdot\chi$. For fixed constant cuts the resulting identity is
\begin{equation}
\begin{aligned}
 \Theta_\eta&=\Theta_{\rm rad}+\delta B_\Sigma+
 \int dA_\gamma\,\Pi_\eta\,\delta\phi,\\
 \frac{\Pi_\eta}{\kappa_g}
 &=8\ee^{2\phi}[uM_{\rm H}]+(\eta-\tfrac12)[\chi^2]
 \\&\quad +\int_{u_-}^{u_+}u\,n^2\,\dd u .
\end{aligned}
\label{eq:master}
\end{equation}
We call $\Pi_\eta$ the scale momentum in the representative with $\delta B_\Sigma$ removed. Its three contributions have units of length squared before multiplication by $\kappa_g$. The identity holds for arbitrary smooth radiation and finite $\phi$ on this conformal slice. The matter correction to $\Pi_\eta/\kappa_g$ is $-8\ee^{2\phi}\int u\mathscr S_M\,\dd u$.

The decomposition in Eq.~\eqref{eq:master} is useful because it puts the dependence on the interior radiation into a single moment of $n^2$. One can instead extract the scalar $\mathcal B_{\rm pot}=\kappa_g\int_\Sigma\dd u\,dA_\gamma(v\cdot c+uv^2/2)$ by integrating $un\cdot\delta v$ by parts in time. At $\eta=0$ this defines the alternative momentum
\begin{equation*}
\begin{aligned}
 \frac{\PiPhi^{\rm ren}}{\kappa_g}
 &=8\int\dd u\,\ee^{2\phi}\Energy-\tfrac12[\chi^2]
 +[u\Jphi[c]]
 \\&\quad -2\int\dd u\,\Jphi[c]\\
 &=\frac{\Pi_0}{\kappa_g}+\tfrac12[u^2]\Jphi[v].
\end{aligned}
\end{equation*}
The last term is the derivative of $(B_\Sigma-\mathcal B_{\rm pot})/\kappa_g=[u^2]\int dA_\gamma v^2/4$. Both scalar subtractions give the same two-form. A value of the momentum alone thus requires a choice of scalar subtraction. A mixed component of $\delta\Theta_\eta$ will provide a test independent of that choice.

For example, consider round data $c=j_{\rm rad}a(u)\mathsf D Y_{\ell m}$ with $a(u_-)=0$ and fixed initial mass. Set $T=\mathsf D Y_{\ell m}$, $\lambda=\lambda_\ell$ and subtract the response of the initial mass. Integrating Eq.~\eqref{eq:nonroundDressedMassEquation} in Eq.~\eqref{eq:master} gives
\begin{equation}
\begin{aligned}
 \frac{\Pi_0(j_{\rm rad})-\Pi_0(0)}{\kappa_g}
 &=j_{\rm rad}\lambda(\lambda-2)[ua]Y_{\ell m}
 \\&\quad -j_{\rm rad}^2 T^2
 \left(\mathcal I_a+\tfrac12[a^2]\right),\\
 \mathcal I_a&=\int_{u_-}^{u_+}(u_+-u)\dot a^2\,\dd u .
\end{aligned}
\label{eq:pulse}
\end{equation}
The linear response vanishes for a pulse that returns to its original shear. The quadratic response then weights early emission more heavily because its mass deficit persists longer. For $a=A\sin^2(\pi(u-u_-)/L)$ one obtains $\mathcal I_a=A^2\pi^2/4$. A change in the initial mass adds $8L\kappa_g\,\delta M_-$ to the momentum at the round source. We can choose a positive initial mass large enough to accommodate the outgoing flux throughout a bounded family of pulses.

\section{Radiation with identical leading data at the cuts}\label{sec:timing}

\subsection{Sharp bounds at fixed energy and displacement memory}\label{subsec:band}

For a prescribed metric and fixed constant cuts, introduce the integrated News square $E$ and its first moment $J$ along each generator,
\begin{equation}
\begin{aligned}
 E&=\int_{u_-}^{u_+}n^2\,\dd u
   =\Jphi\bigl([c]\bigr)-8\ee^{2\phi}[M_{\rm H}],\\
 J&=\int_{u_-}^{u_+}u n^2\,\dd u .
\end{aligned}
\label{eq:fluence}
\end{equation}
Here $\Jphi\bigl([c]\bigr)$ means the adjoint in Eq.~\eqref{eq:Jdefinition} acting on the shear difference. The mass equation determines $E$ from these data. It has no corresponding endpoint formula for $J$ in terms of the same quantities. In a round frame $\kappa_g E$ is the gravitational energy radiated per unit solid angle. At fixed $E$ a common change of time origin shifts $J$ by the same amount for every history, leaving their differences invariant.

The appearance of $J$ in a metric momentum has a close precedent. In their model with gauged Weyl symmetry, Sudhakar and Suthar impose vanishing Weyl flux with a dynamical area element~\cite{Sudhakar:2023uan}. Their area momentum contains the first moment of the News square, a soft term and a function of the area density. Eq.~\eqref{eq:master} instead determines the finite-cut terms from the BMSW two-form and the mass equation with independent initial mass and shear. It requires neither a vanishing Weyl generator nor opposite shear limits. Time-weighted supermomentum fluxes also occur in boost balance~\mbox{\cite{Nichols:2018qac,Compere:2019gft}}. The distinction between the time moment of $n^2$ and the time moments of the tensor $n$ itself will be essential when we impose the higher memory balance laws~\mbox{\cite{Grant:2021hga,Siddhant:2024nft}}.

For $E>0$ two dimensionless numbers quantify the remaining freedom. Set \mbox{$x=(u-u_-)/L$} and define
\begin{equation}
\begin{aligned}
 r&=\frac{|[c]|^2}{LE},\\
 z&=\frac{J-u_- E}{LE}=\frac{1}{E}\int x n^2\,\dd u .
\end{aligned}
\label{eq:rz}
\end{equation}
The memory fraction $r$ measures how much of the squared norm of $n$ lies in its constant component in time. In this subsection $r$ is unrelated to the Bondi radius. The energy centroid $z$ is the mean fractional time of emission. At fixed cut fields and fixed $E$, two histories with centroids $z_1,z_2$ have a momentum difference $\kappa_g LE(z_2-z_1)$ in the representative of Eq.~\eqref{eq:master}.

Cauchy--Schwarz gives $0\le r\le 1$. A large displacement at fixed energy leaves little room for a change in the direction or magnitude of the News. To determine how close the energy centroid must then be to the midpoint, normalize the waveform on the unit interval,
\begin{equation*}
\begin{aligned}
 \nu(x)&=\sqrt{L/E}\,n(u_-+Lx),\\
 d&=\int_0^1\nu\,\dd x=[c]/\sqrt{LE}.
\end{aligned}
\end{equation*}
Thus $\int_0^1\nu^2\,\dd x=1$, $d^2=r$ and $\int_0^1x\nu^2\,\dd x=z$. We use an affine weight as in two-moment inequalities~\cite{Reeves:2020moments}. The remainder in the inequality will measure how closely an observed centroid constrains the time dependence of both polarizations.

For $a>0$ write $\ell_a=\log(1+1/a)$ and $\nu_a=d/[\ell_a(a+x)]$. This profile has the required mean. Expanding the square gives the identity
\begin{equation}
 \int_0^1(a+x)|\nu-\nu_a|^2\,\dd x=a+z-\frac{r}{\ell_a}.
 \label{eq:remainder}
\end{equation}
The cross term depends only on $d$. Nonnegativity bounds $z$ from below by $r/\ell_a-a$ and time reversal gives the same bound for $1-z$. For $0<r<1$ the stationary weight satisfies $r=a(a+1)\ell_a^2$. This is also the condition that $\nu_a$ have unit norm. With $b=\ell_a/2$, the right side decreases strictly from one to zero as $b$ increases. There is a unique maximum, and the bounds are attained,
\begin{equation}
\begin{aligned}
 z_{\min}(r)&\le z\le 1-z_{\min}(r),\\
 z_{\min}(r)&=\tfrac12(1-\coth b+b\,\operatorname{csch}^2 b),\\
 r&=(b/\sinh b)^2 .
\end{aligned}
\label{eq:sharp}
\end{equation}
At the early edge the polarization is fixed by $d$. The same optimal $a$ gives a quantitative test for profiles close to that edge,
\begin{equation}
 \int_0^1|\nu-\nu_a|^2\,\dd x\le\frac{z-z_{\min}(r)}{a}.
 \label{eq:nearEdge}
\end{equation}
In particular the fraction of energy polarized orthogonally to $d$ cannot exceed the right side. The estimate becomes weak at small memory fraction, where $a$ tends to zero. The late edge has the time-reversed estimate.

For $r=1$ the News must be constant and $z=1/2$. For $r=0$ a compact zero-mean pulse with symmetric square can be centered at any $0<z<1$. Neither endpoint is attainable at positive energy. If $E=0$, both memory and $J$ vanish and the ratios are undefined.

\begin{figure}[!htb]
\centering
\includegraphics[width=\linewidth]{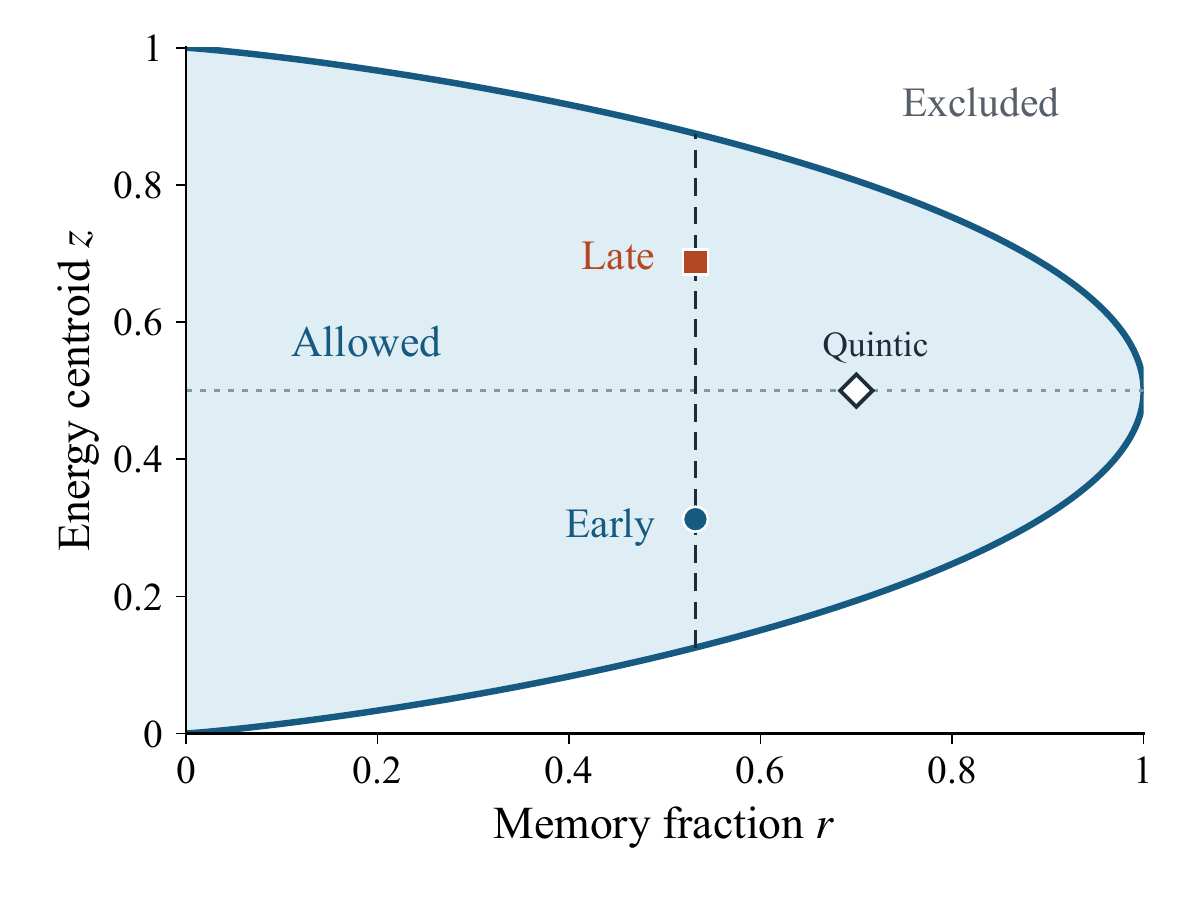}
\caption{Allowed timing of radiation at fixed memory and energy. The shaded interval follows from Eq.~\eqref{eq:sharp}. Its edges correspond to reciprocal News profiles and their time reverses. The vertical segment marks $r=715/1344$. The two filled markers refer to Eq.~\eqref{eq:earlylate}, and the diamond marks the symmetric quintic transition.}
\label{fig:band}
\end{figure}

For smooth News supported away from the cuts, $r=1$ and the edges in Eq.~\eqref{eq:sharp} are excluded. The reciprocal profiles have nonzero endpoint values. In Section~\ref{subsec:globalCentroid} we show that every strict interior value remains attainable even with the angular equation imposed. The proof uses a smooth taper of the reciprocal profiles.

Figure~\ref{fig:band} shows how rapidly the interval narrows near constant News. Expansion at small $b$ gives $|z-1/2|\le\sqrt{(1-r)/3}+O((1-r)^{3/2})$. The quintic transition with derivative $30x^2(1-x)^2$ gives $r=7/10$ and $z=1/2$. Its memory and flux alone allow $0.19379\lesssim z\lesssim0.80621$. This width measures the information lost when the waveform is replaced by those two integrals.

\begin{figure}[!htb]
\centering
\includegraphics[width=\linewidth]{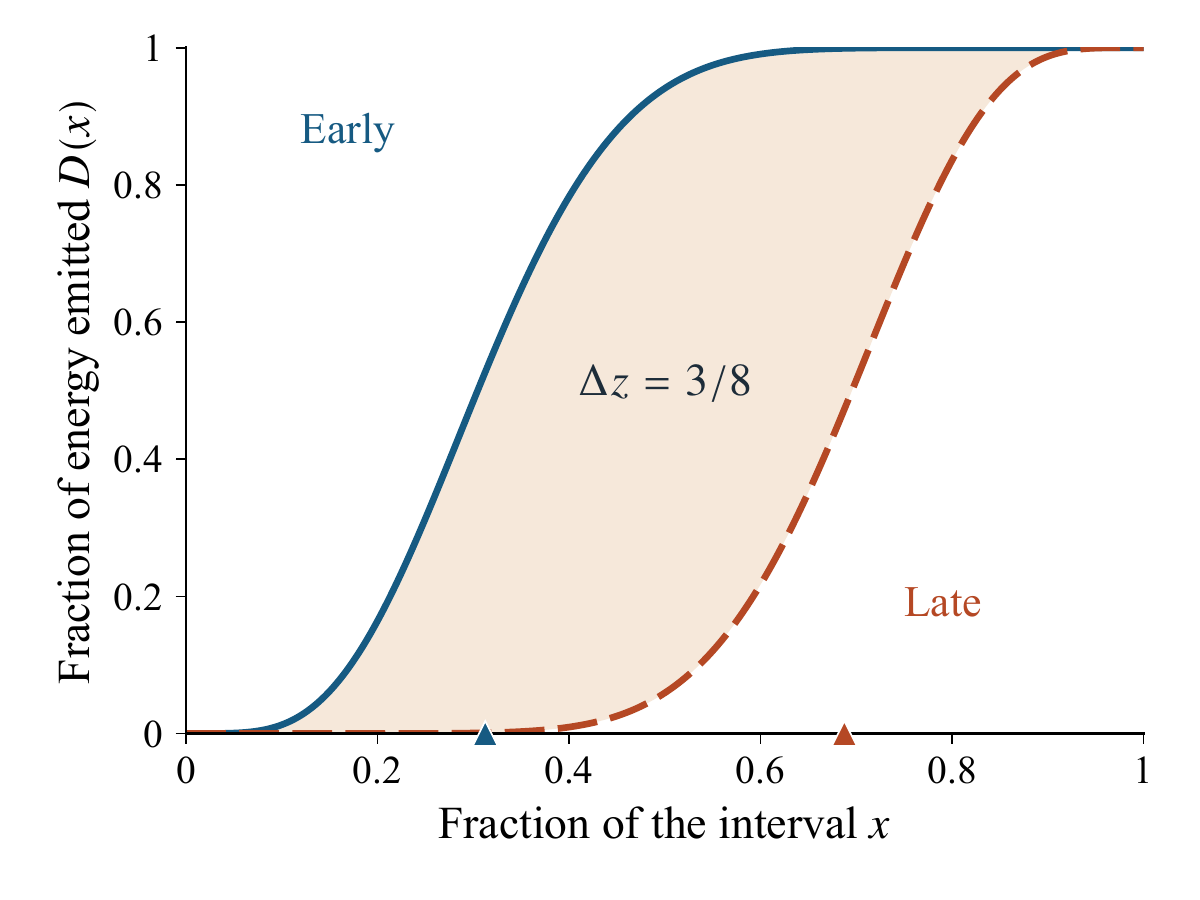}
\caption{Equal energy and memory with different scale momenta. The solid and dashed curves integrate the squared profiles in Eq.~\eqref{eq:earlylate}. Triangles locate the centroids. The shaded area is the difference in those centroids and hence the difference in the normalized history term in Eq.~\eqref{eq:master}.}
\label{fig:history}
\end{figure}

For a concrete comparison, let $n=[c]\,g(x)/L$ and choose
\begin{equation}
\begin{aligned}
 g_{\rm e}(x)&=168x^2(1-x)^5,\\
 g_{\rm l}(x)&=g_{\rm e}(1-x).
\end{aligned}
\label{eq:earlylate}
\end{equation}
Both integrate to unity and have $\int_0^1g^2\dd x=1344/715$. Their centroids are $5/16$ and $11/16$. Figure~\ref{fig:history} plots the normalized cumulative energy $D(x)=E^{-1}\int_{u_-}^{u_-+Lx} n^2\,\dd u$. Since $z=1-\int_0^1D(x)\dd x$, the area between the curves gives a scale momentum difference of $3\kappa_g LE/8$ for identical initial mass and shear. This calculation uses the mass equation alone. The angular-momentum aspect can still distinguish the two profiles. We next ask whether that information can also be held fixed.

\subsection{Matching the mass and angular-momentum aspects}\label{subsec:matched}

An early burst changes the mass gradient for longer. Can one compensate its effect on the final angular-momentum aspect while retaining the same shear and mass at both ends? We first isolate the two terms that can supply the compensation. We then construct waveforms realizing each possibility separately.

We use the canonical angular-momentum aspect $\Pbar_A$ in the same conventions as Eq.~\eqref{eq:leadingconstraints}. With $W_A=D^BC_{AB}$ its evolution is~\cite{Freidel:2021fxf}
\begin{equation}
\begin{aligned}
 \partial_u\Pbar_A&=D_AM+C_{AB}D^BF
 \\&\quad +\tfrac14D^B(D_AW_B-D_BW_A)+\mathcal Q_A,\\
 \mathcal Q_A&=\tfrac18D_A(C^{BC}\NB_{BC})
 \\&\quad +\tfrac14 D_B(\NB^{BC}C_{AC}-C^{BC}\NB_{AC})
 \\&\quad -\tfrac14\NB^{BC}D_A C_{BC}.
\end{aligned}
\label{eq:momentumequation}
\end{equation}
Begin with a round sphere and cuts $u_\pm=\pm L/2$. Take $c=0$ near both cuts, constant $M_-$ and $\Pbar_A^-=0$. We prescribe
\begin{equation}
\begin{aligned}
 E&=2A_0,\\
 J&=j(x^A),
\end{aligned}
\label{eq:target}
\end{equation}
where $A_0>0$ has units of length and $j$ has units of length squared. The final mass is then $M_+=M_--A_0/4$. We take $M_->A_0/4$. The angular equation, however, is sensitive to the integral of the mass. Write $\RC=\int c\,\dd u$. Integrating the mass equation twice gives
\begin{equation}
 8\int M\,\dd u=8L M_-+2H(\RC)-u_+ E+j .
 \label{eq:angmatch}
\end{equation}
The integral of the shear is itself a memory variable. Integration by parts gives $\int(u-u_-)n\,\dd u=-\RC$, or $+\RC$ with weight $u_+-u$~\mbox{\cite{Grant:2021hga,Siddhant:2024nft}}.

Suppose $\RC$ is electric, so that $\RC=\mathsf D f$. Its divergence is $\tfrac12\Dhat_A(2-\Deltahat)f$, whose curl vanishes. Suppose also that at any one time $c$ and $n$ have the same polarization wherever both are nonzero. The first term of $\mathcal Q_A$ integrates to zero by the endpoint condition, and the second vanishes pointwise. The last term measures the angular variation of the waveform. We obtain
\begin{equation}
\begin{aligned}
 8[\Pbar_A]&=\Dhat_A\{2H(\RC)+j\}-2\QA,\\
 \QA&=\int n\cdot\Dhat_A c\,\dd u .
\end{aligned}
\label{eq:twoFluxes}
\end{equation}
This is the first-moment balance law of the higher memory hierarchy specialized to the present sector~\mbox{\cite{Grant:2021hga,Siddhant:2024nft,Siddhant:2026vhq}}. It leaves a constraint on any proposed compensation. The same tensor $c$ has to produce $\RC$, $\QA$, $E$ and $j$.

The freedom to join characteristic data with localized radiation is central to gluing for the Einstein equations~\mbox{\cite{Aretakis:2021lzi,Czimek:2022max}}. In gluing to extremal Kerr horizons, disjoint rotating pulses can cancel weighted symmetric memories while building angular momentum~\cite{Czimek:2026cop}. We work at null infinity and require only the leading constraints. We keep the polarization fixed during each pulse and vary its temporal profile across the sphere. This permits an exact prescription of the first moment of the squared News at each angle.

To avoid a choice of a nonvanishing polarization field on the entire sphere, take five real orthonormal quadrupoles $Y_2^{(i)}$ and put $T_i=\sqrt{\pi/15}\,\mathsf D Y_2^{(i)}$. For every tracefree symmetric tensor $X$,
\begin{equation}
\begin{aligned}
 \sum_i T_i^2&=1,\\
 2\sum_i T_i(T_i\cdot X)&=X .
\end{aligned}
\label{eq:tight}
\end{equation}
Each unscaled tensor has integrated squared norm $12$ by Eq.~\eqref{eq:hess}. Rotational invariance makes the first sum constant. The operator in the second sum is symmetric and commutes with rotations of the two polarizations. Its trace fixes the normalization.

Choose ten disjoint supports, each consisting of an interval in $0<u<L/2$ and its reflection. All profiles are smooth and compactly supported inside these intervals. On the first five supports use even profiles $f_i$ with zero integral and $\int\dot f_i^2\,\dd u=A_0$. Set $g_i=\operatorname{sgn}(u)f_i$ and, on support $i$, take
\begin{equation}
\begin{aligned}
 c&=T_i(f_i\cos\theta_i+g_i\sin\theta_i),\\
 K_i&=\int |u|\dot f_i^2\,\dd u,\\
 \sin(2\theta_i)&=j/K_i .
\end{aligned}
\label{eq:timingControl}
\end{equation}
The late and early lobes have relative weights $1\pm\sin(2\theta_i)$ in the News square. Summing over $i$ gives fluence $A_0$, moment $j$ and zero integrated shear. These pulses give $\QA=0$. Indeed for $c=T_i(p\cos\theta+q_1\sin\theta)$ on one support, integration by parts gives
\begin{equation}
 \int n\cdot\Dhat_A c\,\dd u
 =T_i^2\Dhat_A\theta\int\dot p\,q_1\,\dd u .
 \label{eq:rotation}
\end{equation}
Here $p,q_1$ depend only on time. The angular derivative of the polarization drops out because the integral of a profile times its derivative is zero. For $p=f_i$, $q_1=g_i$ the last integral vanishes separately on each lobe.

For a first solution to Eq.~\eqref{eq:twoFluxes}, set $\QA=0$ on the remaining supports as well. The required electric shear is
\begin{equation}
 \RC=-\mathsf D\mathcal O^{-1}Pj,\qquad \text{with } Q_1j=0 .
 \label{eq:compensate}
\end{equation}
The inverse acts on degrees $\ell\ge2$. Thus $2H(\RC)+j=Q_0j$. A dipole in $j$ would leave a gradient which no electric shear can generate.

To realize Eq.~\eqref{eq:compensate}, choose two even profiles $d_i,e_i$ on support $5+i$, each with integrated derivative square $A_0$. Require $\int d_i\,\dd u=0$, $m_i=\int e_i\,\dd u\ne0$ and $\int\dot d_i\dot e_i\,\dd u=0$. Orthogonalizing against $d_i$ preserves the integral of $e_i$. Take
\begin{equation}
\begin{aligned}
 c&=T_i(d_i\cos\lambda_i+e_i\sin\lambda_i),\\
 \sin\lambda_i&=2(T_i\cdot\RC)/m_i .
\end{aligned}
\label{eq:angularControl}
\end{equation}
Parity gives zero first energy moment and zero angular flux. Eq.~\eqref{eq:tight} gives the desired $\RC$ and another $A_0$ of fluence. Choose the inverse sine branches through zero. The inequalities $|j|<\min_i K_i$ and $2|T_i\cdot\RC|<|m_i|$ hold in a neighborhood of zero, for instance for small $H^s(S^2)$ norm with $s>1$. The final angular-momentum aspect vanishes for every smooth $j$ in this neighborhood with $Q_1j=0$.

\begin{figure}[!htb]
\centering
\includegraphics[width=\linewidth]{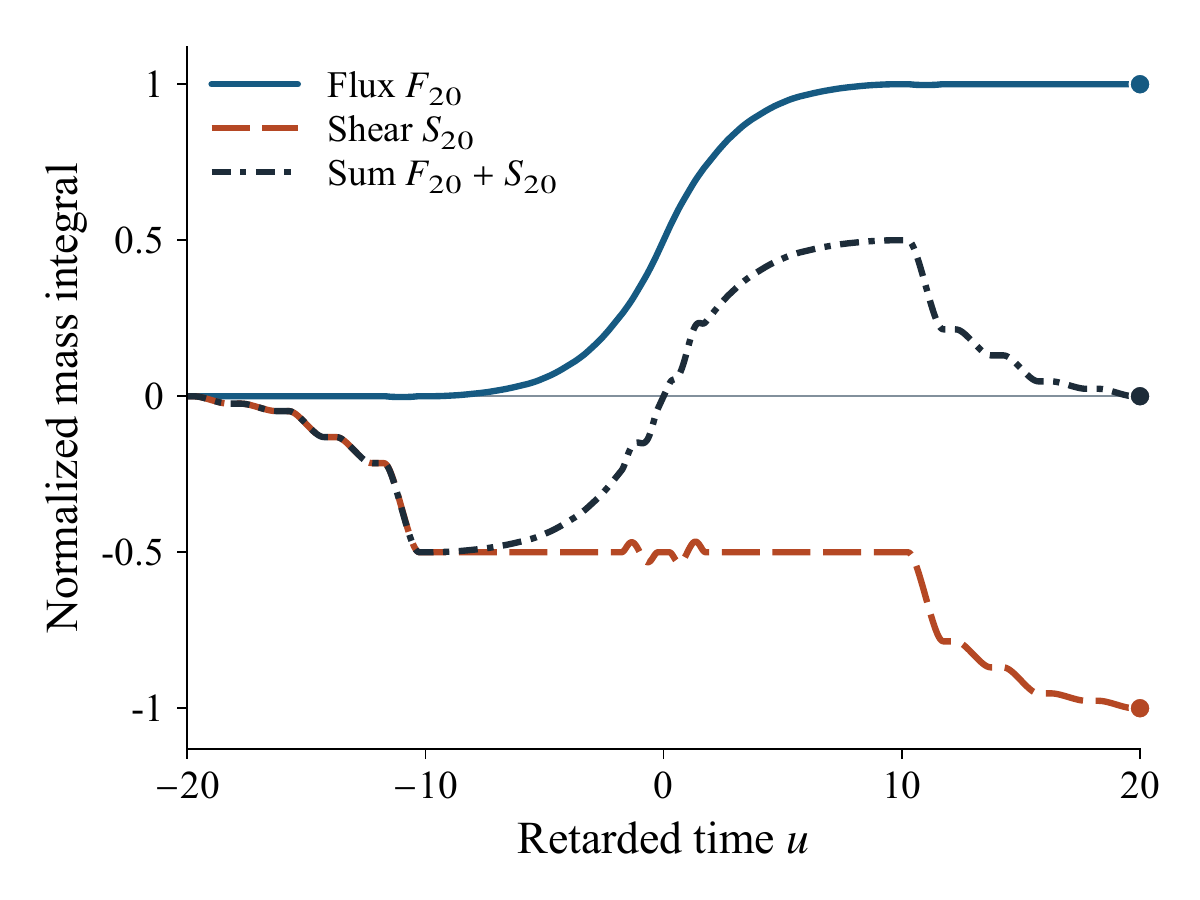}
\caption{Cancellation in the integrated mass quadrupole. The two histories have the same leading fields at the cuts $u=\pm20$. The solid and dashed curves are the flux and shear terms of Eq.~\eqref{eq:massbalance}. The dash-dotted curve gives their sum. We use $j_{20}=0.35$ and $A_0=1$ in the common length units specified in Section~\ref{subsec:pulsecheck}.}
\label{fig:massbalance}
\end{figure}

Figure~\ref{fig:massbalance} shows how the electric shear compensates the mass gradient for $j=j_{20}Y_{20}$ compared with $j=0$. Denote the difference by $\Delta$ and the $Y_{20}$ coefficient of a scalar by a subscript $20$.

At retarded time $u$ the two contributions to the integrated mass difference are
\begin{equation}
\begin{aligned}
 F_{20}(u)&=\frac{1}{j_{20}}\int_{u_-}^u
 (s-u)\,\Delta(n^2)_{20}(s)\,\dd s,\\
 S_{20}(u)&=\frac{2}{j_{20}}\int_{u_-}^u
 H(\Delta c)_{20}(s)\,\dd s,\\
 F_{20}(u)+S_{20}(u)&=\frac{8}{j_{20}}\int_{u_-}^u
 \Delta M_{20}(s)\,\dd s .
\end{aligned}
\label{eq:massbalance}
\end{equation}
At the last cut the flux contribution equals one because the fluences agree and the first moments differ by $j_{20}$. The shear contribution is minus one by Eq.~\eqref{eq:compensate}. Their sum reaches both $-1/2$ and $1/2$ between the cuts in this example. The cancellation thus removes the net effect of the mass gradient on the final angular-momentum aspect even though the intermediate mass distributions differ.

\subsection{Varying the energy centroid at fixed first News moment}\label{subsec:flux}

The electric compensation changes the first moment of the tensor News. One might therefore expect this additional memory to determine the energy centroid. We now impose $\RC=0$ and show that every smooth centroid strictly between the cuts can still be realized. The angular dependence of the pulse shape supplies the missing flux in Eq.~\eqref{eq:twoFluxes}.

Retain the first five pulses and the first line of Eq.~\eqref{eq:angularControl}. On each of the last five supports keep the even function $d_i$ of zero mean but replace its partner by an odd one. Define
\begin{equation}
\begin{aligned}
 L_i&=\int |u|\dot d_i^2\,\dd u,\\
 e_i&=b_i\left(\dot d_i+\frac{A_0}{2L_i}\operatorname{sgn}(u)d_i\right),
\end{aligned}
\label{eq:oddPartner}
\end{equation}
where $b_i>0$ normalizes $\int\dot e_i^2\,\dd u$ to $A_0$. The support avoids the origin. The first term in $e_i$ produces angular flux, while the second cancels the accompanying change of the energy moment. Indeed
\begin{equation}
\begin{aligned}
 I_i&=\int\dot d_i e_i\,\dd u=b_i A_0,\\
 \int u\dot d_i\dot e_i\,\dd u
 &=b_i\left(-\frac{A_0}{2}+\frac{A_0}{2L_i}L_i\right)=0 .
\end{aligned}
\label{eq:oddOverlap}
\end{equation}
The first identity uses the vanishing of $\int\dot d_i d_i\,\dd u$ on each lobe. The second uses integration by parts on $u\dot d_i\ddot d_i$. Parity removes the cross term in the fluence and the diagonal terms in the energy moment. Thus the last five pulses contribute $A_0$ to $E$ and zero to $J$ for every choice of the angles $\lambda_i$. Both temporal profiles now have zero integral.

Choose $\lambda_i=j/(2I_i)$. By Eqs.~\eqref{eq:tight} and \eqref{eq:rotation},
\begin{equation}
 \QA=\sum_i T_i^2 I_i\Dhat_A\lambda_i
 =\tfrac12\Dhat_A j .
 \label{eq:angularFlux}
\end{equation}
Consequently $[\Pbar_A]=0$, including for a dipole in $j$. The integrated shear and the zeroth and first moments of $n$ all vanish. Since the shear vanishes in neighborhoods of both cuts, the mass and angular equations give the same fields throughout these neighborhoods for every member of the family.

This distinction between the two solutions has an observable counterpart. In the round vacuum conventions of Nichols~\cite{Nichols:2018qac}, write the electric shear as $\mathsf D\Phi$ and the null contribution as $\mathcal O\dot\Phi_{\rm n}=P n^2$. The center-of-mass memory potential with this contribution subtracted obeys
\begin{equation}
\begin{aligned}
 \Delta\mathcal K&=-\int u(\dot\Phi-\dot\Phi_{\rm n})\,\dd u,\\
 \mathcal O\Delta\mathcal K&=2H(\RC)+Pj .
\end{aligned}
\label{eq:CMmemory}
\end{equation}
The second line follows by integration by parts with vanishing endpoint shear. In the electric construction this combination vanishes. With the odd partners it equals $Pj$, even though the first tensor moment vanishes. The two choices fix different memory observables.

\subsection{Matching on a nonround sphere}\label{subsec:nonroundMatching}

We now extend the odd-partner construction to an arbitrary smooth conformal factor and remove the smallness restriction on the centroid. It is useful to distinguish the actual metric $\ee^{2\phi}\gamma$ from the metric $\ee^{2\varphi}\gamma$ for which the pulses are chosen. The latter specifies the relative fluence in the two sets of pulses. For a constant $\zeta>0$ set $w=\zeta\ee^{2\varphi}$ with $0<w<2$ everywhere. Multiply the first five shears by $\sqrt{2-w}$ and the last five by $\sqrt w$. The angles are now
\begin{equation}
\begin{aligned}
 \sin(2\theta_i)&=\frac{j}{(2-w)K_i},\\
 \lambda_i&=\frac{j}{2w I_i}.
\end{aligned}
\label{eq:weightedAngles}
\end{equation}
At $w=1$ we recover the preceding construction. The two fluences add to $2A_0$, the energy moment is $j$ and $\RC=0$. Derivatives of the amplitudes give endpoint squares as in Eq.~\eqref{eq:rotation}. Hence
\begin{equation}
 \QA=\frac{w}{2}\Dhat_A(j/w)
 =\tfrac12\Dhat_A j-j\Dhat_A\varphi .
 \label{eq:weightedFlux}
\end{equation}

For each fixed $\varphi$, this prescription realizes the whole open interval allowed by the zero-memory bound. In fact let $j$ be any smooth function with
\begin{equation}
 \|j\|_\infty<\tfrac L2 E,\qquad \text{with } E=2A_0 .
 \label{eq:fullRange}
\end{equation}
Choose $\zeta$ sufficiently small that $\min(2-w)A_0 L/2>\|j\|_\infty$. Place the first five pairs of lobes sufficiently close to the two cuts that $\min(2-w)\min_i K_i>\|j\|_\infty$. This is possible since $K_i/A_0$ is the mean of $|u|$ in the $i$th pair. The remaining supports fit in the interior. The second angle in Eq.~\eqref{eq:weightedAngles} has no range restriction. A single choice of supports and $\zeta$ works in a neighborhood of the prescribed $j$. As a centroid approaches either cut we obtain no uniform lower bound on the pulse widths or upper bound on the angular derivatives. Equality at the edge would require all the energy to be concentrated on a cut.

One can require much more than $\RC=0$ without shrinking this interval. Fix an integer $N\ge1$. On each positive lobe take $f_i$ and $d_i$ proportional to the $N$th time derivative of a smooth compactly supported bump, then reflect evenly and normalize. Integration by parts makes every moment of these profiles of degree less than $N$ vanish separately on each lobe. Multiplication by $\operatorname{sgn}(u)$ preserves these zeros, as does taking one more derivative. Thus $g_i$ and the odd partner in Eq.~\eqref{eq:oddPartner} have the same zeros. With the amplitudes and angles independent of $u$, the full waveform satisfies
\begin{equation}
 \int u^p n\,\dd u=0,\qquad \text{for }p=0,\ldots,N .
 \label{eq:finiteMoments}
\end{equation}
For $p=0$ this is the endpoint condition. For $p\ge1$ it follows from $-p\int u^{p-1}c\,\dd u=0$. Neither the overlap in Eq.~\eqref{eq:oddOverlap} nor the support argument for Eq.~\eqref{eq:fullRange} changes. Consequently the Fourier transform of the News can vanish through order $N$ at zero frequency for every centroid in that interval. The profiles depend on $N$. Vanishing of the entire sequence for a single waveform would force $n=0$ by density of polynomials on a finite interval. These statements concern the raw tensor moments. They place no such requirement on the nonlinear fluxes in the higher memory laws~\mbox{\cite{Siddhant:2024nft,Siddhant:2026vhq}}.

To verify the matching, hold fixed the initial improved mass $M_{{\rm H},-}$ and the initial angular-momentum aspect. Let $\Delta_j$ denote the difference from the $j=0$ solution at the same $\phi,\varphi$. The change of $M_{\rm H}$ across the slab is independent of $j$ by Eq.~\eqref{eq:nonroundDressedMassEquation}. Its time integral depends on the first News moment and on $j$. The first tensor moment vanishes, and the term converting $M_{\rm H}$ back to $M$ integrates to the same value for both solutions since $\RC=0$. Thus
\begin{equation}
 8\,\Delta_j\int M\,\dd u=\ee^{-2\phi}j .
 \label{eq:nonroundIntegral}
\end{equation}

In Eq.~\eqref{eq:momentumequation} all linear shear terms have the same time integral for the two histories. To check the quadratic terms, substitute $C=\ee^\phi(c+uv)$ and $\NB=\ee^\phi(n+v)$. Cross terms with $v$ drop out because $\int c\,\dd u=\int u n\,\dd u=0$, also after angular differentiation. Within each support the polarization is fixed, so $\int n_{AB}c_{CD}\,\dd u=0$ for every set of indices. This eliminates the connection terms and derivatives of the conformal rescaling in the last line of Eq.~\eqref{eq:momentumequation}. Only the angular derivative of the profile survives. Combining the two contributions yields
\begin{equation}
\begin{aligned}
 \Delta_j\Pbar_A^+
 &=\tfrac18 D_A(\ee^{-2\phi}j)-\tfrac14\ee^{-2\phi}\QA\\
 &=-\tfrac14\ee^{-2\phi}j D_A(\phi-\varphi).
\end{aligned}
\label{eq:nonroundMatch}
\end{equation}
For $\varphi=\phi$ the entire set of histories agrees in $q,C,M,\Pbar_A$ near both cuts. In particular these data include all their angular and time derivatives there. For matching throughout an open set of $j$, Eq.~\eqref{eq:nonroundMatch} allows precisely a spatially constant difference between the two conformal factors within this construction.

\subsection{Pairing a change of history with a change of metric}\label{subsec:mixed}

The distinction between the two metrics determines which variations can detect the timing of radiation. Work locally with fixed supports, $A_0$, $\zeta$ and $M_{{\rm H},-}$. At fixed $u$, replace the angular derivative in Eq.~\eqref{eq:rotation} by a field variation. The first five pulses again give zero. The others give
\begin{equation}
\begin{aligned}
 \kappa_g^{-1}\Theta_{\rm rad}
 &=\sphint w\sum_i T_i^2 I_i\,\delta\lambda_i\\
 &=\sphint\left(\tfrac12\delta j-j\,\delta\varphi\right).
\end{aligned}
\label{eq:targetRadiation}
\end{equation}
Since $\RC=0$ and the cuts are centered, $B_\Sigma=0$ and $[\chi^2]=0$. The mass term in Eq.~\eqref{eq:master} is
\begin{equation*}
 8\ee^{2\phi}[uM_{\rm H}]=8L\ee^{2\phi}M_{{\rm H},-}-u_+ E .
\end{equation*}
At fixed $M_{{\rm H},-}$ and $E$, multiplying this expression by $\delta\phi$ gives a closed one-form. Adding the contribution of the energy moment gives the full pullback
\begin{equation}
 \Omega_\eta=\kappa_g\sphint\delta j\wedge\delta(\phi-\varphi).
 \label{eq:twoScales}
\end{equation}

At a matched background take $V_k$ to change $j$ by $k$ with both metrics fixed. Take $X_h$ to change $\phi$ by $h$ at fixed $\varphi$ and hence fixed $c$, continuing the other fields by the constraints. Then
\begin{equation}
 \Omega_\eta(V_k,X_h)=\kappa_g\sphint h k .
 \label{eq:mixed}
\end{equation}
Only $V_k$ must preserve the cut fields. The independent variation $X_h$ probes whether those fields determine the metric response. At the round metric every real harmonic $h=k=Y_{\ell m}$ with $\ell\ge2$ gives $\kappa_g$ in the chosen unit of $j$. Such variations preserve area and center to first order. More generally the constraints in Eq.~\eqref{eq:areaCenter} remove only finitely many directions. The pairing therefore has infinite rank on the remaining tangent space.

Any two-form pulled back from the matched leading fields near the cuts annihilates $V_k$, even if the underlying functional uses derivatives of those fields. Adding a scalar variation to the potential leaves its curl unchanged. Neither operation can cancel Eq.~\eqref{eq:mixed}. The result also survives a common change of time origin, since the resulting shift of $J$ is proportional to the common $E$. These statements concern the two-form. A change of primitive can redistribute terms in the momentum itself.

If the pulses are readjusted as the metric changes so that $\varphi=\phi$ along the family, Eq.~\eqref{eq:twoScales} vanishes. A spatially constant but variable difference $a=\phi-\varphi$ leaves just $\kappa_g\,\delta(\int j\,dA_\gamma)\wedge\delta a$. Matching at one background and transporting the matching condition through a metric variation give different answers. This is why the fixed-waveform prescription is part of the physical question.

\subsection{Checks in Bondi variables}\label{subsec:pulsecheck}

The two ways of matching the angular aspect provide a sign check independent of the decomposition in Eq.~\eqref{eq:master}. At the round metric $X_h\chi=2u\mathsf D h$ and $X_h\dot\chi=2\mathsf D h$. Differentiate the shear term of Eq.~\eqref{eq:rawConformalPotential} and integrate by parts in time. The endpoint variations of the dressed shear vanish. For the area term use $\Energy=M+H(c)/4$ and Eq.~\eqref{eq:angmatch}. Writing $\omega_{\rm shear}$ and $\omega_{\rm area}$ for the two contributions evaluated on $(V_k,X_h)$ in units of $\kappa_g$, we find
\begin{equation}
\begin{aligned}
 \omega_{\rm shear}&=-4\sphint \mathsf D h\cdot V_k\RC,\\
 \omega_{\rm area}&=\sphint h\{k+4H(V_k\RC)\}.
\end{aligned}
\label{eq:splitPair}
\end{equation}
The terms containing $V_k\RC$ cancel by adjointness. The electric construction with $h=k=Y_{20}$ gives $(2,-1)$. With the odd partners the split is $(0,1)$ for any unit harmonic. Omitting the angular divergence in $\Energy$ would spoil the first check while leaving the second unchanged.

For Fig.~\ref{fig:massbalance} and the following checks use $A_0=1$, $u_\pm=\pm20$ and $j=0.35Y_{\ell 0}$ in common length units. Order the quadrupoles as $m=0$, the cosine and sine modes with $|m|=2$, then those with $|m|=1$. The support pairs have centers $\pm(2i-1)$ for $i=1,\ldots,10$ and half-width $0.85$. On each lobe let $x$ be the centered coordinate divided by the half-width and let $p=\exp[1-1/(1-x^2)]$ on $|x|<1$, zero elsewhere. Use even profiles proportional to $(x^2-\int x^2p/\int p)p$ and normalize in the derivative norm. In the electric construction orthogonalize $p$ against the even profile for each of the last five supports.

For the quadrupole in Fig.~\ref{fig:massbalance}, project the squared News and the shear separately, transferring $H$ to $Y_{20}$ by parts. We use Gauss--Legendre quadrature in $\cos\theta$, uniform azimuthal sampling and composite Gauss--Legendre integration in time, with lobe edges at cell boundaries. Increasing the angular orders from $(16,32)$ to $(24,48)$, halving the time step from $0.01$ to $0.005$ and raising the order per cell from six to ten changes all three curves by less than $2\times10^{-12}$ at common sample points. For Eq.~\eqref{eq:splitPair} increasing the polar, azimuthal and per-lobe orders from $(16,32,128)$ to $(20,40,192)$ changes the two contributions by less than $4\times10^{-13}$.

For the odd partners choose $h=k=Y_{10}$, with the center free. Project each angular covector onto $\Dhat_A Y_{10}$ using $\tfrac12\int dA_\gamma\,\Dhat^A Y_{10}$. The mass gradient gives $0.04375$ and the angular flux gives $0.175$ before multiplication by $-1/4$. At orders $(20,40,192)$ the absolute residual in the projected angular aspect is below $10^{-16}$. Raising the orders to $(24,48,256)$ changes the projected quantities by less than $10^{-13}$.

For a nonround test set $\phi=0.12Y_{20}$, $\zeta=1$ and take either $\varphi=\phi$ or $\varphi=0.08Y_{22}$ with the real cosine harmonic. We evaluate the covariant angular derivative with the nonround connection and take profile variations by complex differentiation. At orders $(20,40,192)$ the maximum absolute component error in Eq.~\eqref{eq:nonroundMatch} at the quadrature nodes is below $3\times10^{-14}$ in a round orthonormal frame. The pairings of the dipole history with independent dipole variations of $\phi$ and $\varphi$ give $+1$ and $-1$ in the same units. Their sum has magnitude below $6\times10^{-15}$ at both $(16,32,128)$ and $(20,40,192)$.

To check Eq.~\eqref{eq:finiteMoments} beyond the first moment, use the fourth local derivative of $p$ on each positive lobe, reflected evenly. At $(\cos\theta,\mathrm{azimuth})=(1/2,\pi/7)$ and $(-1/3,\pi/5)$ we integrate $(u/20)^r n$ for $0\le r\le4$ in the dipole example. We fix the normalizations using 16 cells of 64 nodes per lobe. At 128, 192 and 256 nodes over each full lobe the largest round norm of the ten integrals falls from $1.62\times10^{-7}$ to $9.76\times10^{-12}$ to $2.25\times10^{-14}$. The fifth moment on the first generator stays near $7.50\times10^{-11}$ at 256 and 320 nodes.

\subsection{The attainable interval with displacement memory}\label{subsec:globalCentroid}

Does the angular equation narrow the band in Fig.~\ref{fig:band} when the displacement memory is nonzero? The answer at the level of the leading constraints is no. A small amount of energy suffices to adjust the final angular-momentum aspect if angular gradients of the radiation are unrestricted. A choice of polarization and pulse time on each generator need not be smooth on the sphere. We construct a smooth family directly.

Fix the smooth metric, the two constant cuts, $c_-=0$ and the initial mass and angular-momentum aspects. Prescribe a smooth tracefree displacement $\mu_{AB}=[c_{AB}]$, a positive smooth $E$, and a smooth $z$ obeying
\begin{equation}
\begin{aligned}
 r&=\mu^2/(LE)<1,\\
 z_{\min}(r)&<z<1-z_{\min}(r),
\end{aligned}
\label{eq:interior}
\end{equation}
where $z_{\min}(0)=0$. The final mass must obey Eq.~\eqref{eq:fluence}. We will realize these data with $n$ supported away from both cuts and any prescribed smooth final $\Pbar_A^+$. We do not prescribe the higher tensor moments in this construction.

Reserve a short early interval centered at $u_0$ for pulses with zero integrated shear and zero displacement. Assign them a small constant fluence $\epsilon>0$ and first moment $u_0\epsilon$. The rest of the waveform must have fluence $E_*=E-\epsilon$ and centroid
\begin{equation}
 z_*=\frac{Ez-\epsilon x_0}{E_*},\qquad \text{where }x_0=(u_0-u_-)/L .
 \label{eq:residualCentroid}
\end{equation}
Compactness and the strict inequalities in Eq.~\eqref{eq:interior} allow a common $\epsilon$ and interval width sufficiently small that the remaining problem stays strictly inside the band.

First construct the part carrying the displacement. In the variable $x=(u-u_-)/L$ choose a nonnegative smooth cutoff $\rho$ equal to one except near the ends and zero through the reserved interval and near $x=1$. With $s>-1$ set
\begin{equation}
\begin{aligned}
 Z_s&=\int_0^1\frac{\rho(x)}{1+sx}\,\dd x,\\
 g_s(x)&=\frac{\rho(x)}{Z_s(1+sx)},\\
 n_0&=\frac{\mu}{L}g_s(x).
\end{aligned}
\label{eq:taperedShape}
\end{equation}
Choose $s$ at each angle so that the mean of $x$ under the normalized density proportional to $g_s^2$ is $z_*$. This mean is strictly decreasing in $s$. Its derivative is $-2$ times the covariance of $x$ and $x/(1+sx)$, where the covariance is positive since both functions are strictly increasing. For $\rho=1$ the mean covers $(0,1)$ and both edges of Eq.~\eqref{eq:sharp} are obtained by varying $s$, with $s=0$ giving the midpoint. The reciprocal profile maximizes the squared mean of normalized News for a given centroid, by Eq.~\eqref{eq:remainder} or its time reverse. Thus the required displacement costs strictly less energy than $E_*$,
\begin{equation}
 E_{\rm rem}=E_*-\frac{\mu^2}{L}\int_0^1 g_s^2\,\dd x>0 .
 \label{eq:spareEnergy}
\end{equation}
For the untapered problem the values of $s$ lie in a compact subinterval of $(-1,\infty)$ since the centroids stay away from zero and one. On a slightly larger compact interval the mean and its derivative converge uniformly to their untapered values as the end regions shrink. The strict energy margin persists uniformly. Hence sufficiently narrow tapers admit a smooth solution $s(x^A)$ and Eq.~\eqref{eq:spareEnergy} still holds. This construction is regular even at a zero of $\mu$.

To supply $E_{\rm rem}$ without disturbing the centroid, choose ten disjoint lobes in the region $\rho=1$, five earlier than $\min z_*$ and five later than $\max z_*$. On each lobe take a nonzero compact function $b$ with $\int b\,\dd x=\int xb\,\dd x=0$. Set $v_s$ proportional to $(1+sx)b$ and normalize it by $\int v_s^2\,\dd x=1$. Then
\begin{equation*}
 \int v_s\,\dd x=\int g_sv_s\,\dd x=\int xg_sv_s\,\dd x=0 .
\end{equation*}
Thus both weighted cross terms with $n_0$ vanish. For the $i$th early and late pair denote the two centroids of $v_s^2$ by $z_i^-<z_*<z_i^+$ and set $t_i=(z_*-z_i^-)/(z_i^+-z_i^-)$. Add to $n_0$ the News
\begin{equation}
 \sqrt{\frac{E_{\rm rem}}{L}}
 \sum_i T_i\left(\sqrt{1-t_i}\,v_{s,i}^-+\sqrt{t_i}\,v_{s,i}^+\right).
 \label{eq:fillEnergy}
\end{equation}
Disjointness and Eq.~\eqref{eq:tight} give precisely the remaining energy with mean $z_*$. Integrating this News together with $n_0$ gives the desired shear after the reserved interval.

It remains to show that the reserved energy can supply any required angular flux. In the early interval place six groups of five odd-partner pairs, all on disjoint supports about $u_0$. Use Eqs.~\eqref{eq:oddPartner} and \eqref{eq:oddOverlap} with $u$ replaced by $u-u_0$ and derivative norm squared $\epsilon/3$. In one group multiply all shears by a positive angular amplitude $a$ and set $\lambda_i=\Lambda/I_i$. By Eq.~\eqref{eq:rotation} this group contributes
\begin{equation}
\begin{aligned}
 E_{\rm group}&=a^2\epsilon/3,\\
 J_{\rm group}&=u_0 E_{\rm group},\\
 \mathcal B_A^{\rm group}&=a^2\Dhat_A\Lambda .
\end{aligned}
\label{eq:oneGroup}
\end{equation}
Let $X_d$, $d=1,2,3$, be the Cartesian coordinate functions of the unit sphere. Every smooth one-form $\alpha_A$ is $\sum_d f_d\Dhat_A X_d$ with $f_d=\alpha^B\Dhat_B X_d$ using the round metric. Take a constant $B>\max_d\|f_d\|_\infty$. For each $d$ use two groups with
\begin{equation}
\begin{aligned}
 a_{d,\pm}^2&=\tfrac12(1\pm f_d/B),\\
 \Lambda_{d,\pm}&=\pm B X_d .
\end{aligned}
\label{eq:arbitraryFlux}
\end{equation}
Their total fluence and moment are $\epsilon$ and $u_0\epsilon$, independent of $\alpha_A$, while the sum of the six fluxes is $\alpha_A$.

Compute the final angular aspect $\Pbar_A^{+,0}$ first with $\alpha_A=0$, including the early mass change $-\ee^{-2\phi}\epsilon/8$ and the subsequent evolution due to its gradient. Varying $\alpha_A$ preserves the mass at the end of the early interval and its integral over that interval. It also leaves the later shear and mass unchanged. The calculation leading to Eq.~\eqref{eq:nonroundMatch} therefore changes the final aspect only by $-\ee^{-2\phi}\alpha_A/4$. The angular equation is independent of $\Pbar_A$ on its right side, so the change propagates unchanged. Taking
\begin{equation}
 \alpha_A=4\ee^{2\phi}(\Pbar_A^{+,0}-\Pbar_A^+)
 \label{eq:closeAngular}
\end{equation}
gives the prescribed endpoint. The construction explains why positive fluence and strict interior timing leave this freedom. The angle $\Lambda/I_i$ can vary rapidly when the reserved energy is small. Additional bounds on angular or time derivatives could restrict the interval. No uniform bounds of this kind are assumed here.

The result gives a sharp measure of the information lost by a metric measurement restricted to the two cuts. For a smooth scale variation $h$ compare two histories, labeled $1,2$, with the same endpoint fields. Define $\Delta_h$ as the difference of the momenta in Eq.~\eqref{eq:master} smeared against $h$. Since all cut terms cancel and the fluences agree,
\begin{equation}
\begin{aligned}
 \Delta_h&=\kappa_g L\sphint hE(z_2-z_1),\\
 \sup|\Delta_h|&=\kappa_g L\sphint |h|E\{1-2z_{\min}(r)\}.
\end{aligned}
\label{eq:smearRange}
\end{equation}
The upper bound follows from Eq.~\eqref{eq:sharp}. To see sharpness for a source that changes sign, approximate the positive continuous half-width $\tfrac12-z_{\min}(r)$ uniformly from below by smooth positive functions $b_\delta$. Choose
\begin{equation*}
 z_{2,1}=\tfrac12\pm b_\delta\,\frac{h}{\sqrt{h^2+\delta^2}} .
\end{equation*}
Both centroids lie strictly inside the band for $\delta>0$. The construction above realizes them at the same prescribed final angular-momentum aspect. Taking $\delta$ to zero gives Eq.~\eqref{eq:smearRange} by dominated convergence. For constant $E$ and zero displacement, the spread is $\kappa_g LE\int |h|\,dA_\gamma$ even for a source of zero mean. One can approach it while setting all tensor moments through a fixed finite order to zero by using Eq.~\eqref{eq:finiteMoments} on the two histories with common supports. This last comparison uses the common angular aspect produced by that construction.

\section{Vacuum integrability and the choice of corner}\label{sec:vacuum}

\subsection{The curl on the Minkowski family}\label{subsec:minkowski}

A mixed variation involving radiation leaves open a separate question. Can variations of the metric alone have a nonzero pairing when the spacetime is flat? Change the conformal frame of a fixed Minkowski spacetime while holding the two Bondi cuts fixed. The finite vacuum transformations are known~\mbox{\cite{Compere:2018ylh,Freidel:2021fxf,FlanaganNichols:2024NonlinearBMSW}}. Choose the section through zero shear at $u=0$, so that $c=0$ throughout. In particular,
\begin{equation*}
\begin{aligned}
 C_{AB}&=-u\Geroch_{AB},\\
 U^A&=\tfrac u4D^AR,\\
 M&=-\tfrac u8\Geroch_{AB}\Geroch^{AB}.
\end{aligned}
\end{equation*}
These data have $M_{\rm H}=M_{\rm cov}=0$ and $n=0$. The derivative of $M$ in Eq.~\eqref{eq:massequation} comes entirely from $\NB_{AB}\NB^{AB}$ after the curvature terms cancel. The physical News flux and the spacetime Weyl tensor both vanish. A finite symplectic response on this family can therefore arise from the frame and its endpoints alone.

Write $\mathcal U_2=[u^2]$ and $I_v=\int dA_\gamma\,v^2$. Substitution into Eq.~\eqref{eq:master} gives the full pullback
\begin{equation}
 \Theta_\eta^{\rm vac}=\kappa_g\mathcal U_2
 \left\{\tfrac12\delta I_v+
 (\eta-\tfrac12)\int dA_\gamma\,v^2\delta\phi\right\}.
 \label{eq:nonroundVacuumPotential}
\end{equation}
For $\eta=0$ one can also obtain this expression directly from $\Energy=-u(\Geroch_{AB}\Geroch^{AB}+D^2R)/8$. The equivalence follows from $\Jphi[v]=\Deltahat R-v^2$, which is Eq.~\eqref{eq:Eidentity} on this solution. On a single normalized harmonic $\phi=\epsilon Y_{\ell m}$ the leading response is $2\kappa_g\mathcal U_2\lambda_\ell(\lambda_\ell-2)\epsilon\,\delta\epsilon$. It is a scalar variation. To test integrability one needs two independent tangents.

For commuting tangents $\sigma,\tau$, vary $v$ as
$\delta_\sigma v_{AB}=-\sigma v_{AB}+2\ee^{-\phi}D_{\langle A}D_{B\rangle}\sigma$. In the antisymmetric part the undifferentiated term drops out. After converting the measure and indices to $q$, the remaining integral is
\begin{equation}
\begin{aligned}
 &\int dA_\gamma\,(\tau\delta_\sigma v^2-\sigma\delta_\tau v^2)\\
 &\quad=-4\int dA_q\,\Geroch^{AB}
  (\tau D_AD_B\sigma-\sigma D_AD_B\tau)\\
 &\quad=-2\int dA_q\,D^AR(\sigma D_A\tau-\tau D_A\sigma).
\end{aligned}
\label{eq:curlProof}
\end{equation}
The symmetric product of first derivatives cancels by the symmetry of $\Geroch$, leaving its divergence in Eq.~\eqref{eq:gerochconformal}. The density $dA_q\,q^{AB}$ is conformally invariant. Hence
\begin{equation}
\begin{aligned}
 \Omega_\eta^{\rm vac}(\sigma,\tau)
 &=(1-2\eta)\kappa_g\mathcal U_2\,\mathcal K_R(\sigma,\tau),\\
 \mathcal K_R(\sigma,\tau)
 &=\int dA_\gamma\,\tau[\Deltahat,R]\sigma .
\end{aligned}
\label{eq:vacuumPotentialCurl}
\end{equation}
Here $R$ acts by multiplication. In particular, different degrees of spherical harmonics couple through the varying curvature. Within an eigenspace the skew pairing is zero even if $R$ varies.

There is a direct comparison with the extension in the Barnich--Troessaert bracket~\mbox{\cite{Barnich:2011mi,Freidel:2021fxf}}. Its pure supertranslation part in our order of arguments is
\begin{equation*}
 K_{\rm BT}(f,g)=\kappa_g\int dA_q\,
 (fD_Ag-gD_Af)D^AR .
\end{equation*}
For the unshifted corner, Eq.~\eqref{eq:curlProof} implies
\begin{equation}
 \Omega_0^{\rm vac}(\sigma,\tau)
 =\left[K_{\rm BT}(u\sigma,u\tau)\right] .
 \label{eq:BTdifference}
\end{equation}
Each value of $u$ on the right is a constant cut label. This identity relates two bilinear forms with different arguments in phase space. The left side varies the metric, while the right side inserts two functions into an established charge kernel. It does not assign a central extension to the Weyl transformations. In particular the centerless covariant BMS prescription improves the charges and fluxes in a different variational problem~\cite{RignonBret:2024}.

\subsection{Rank after imposing smooth constraints}\label{subsec:rank}

The curvature gradient determines whether the response can be eliminated by fixing a few collective coordinates. Suppose $D R$ is nonzero on an open patch. For a test function $h$ supported there, Eq.~\eqref{eq:curlProof} gives
\begin{equation}
 \mathcal K_R(h,Rh)=\int dA_\gamma\, h^2|\Dhat R|^2 .
 \label{eq:patch}
\end{equation}
In this evaluation $Rh$ is a tangent at the given background, extended as a constant direction when differentiating. It follows that each patch with $|\Dhat R|>0$ supplies a pair of tangents with a strictly positive value of $\mathcal K_R$.

Now impose $k$ regular scalar constraints on the smooth sources. Their linearizations are functionals $\ell_i$ on the tangent space. To have both tangents in the constrained space it suffices to solve $\ell_i(h)=\ell_i(Rh)=0$. Any $2k+1$ linearly independent bumps in the patch admit a nonzero linear combination satisfying these conditions. Repeating the construction in arbitrarily many disjoint patches gives independent pairs, with zero cross pairings by locality. The restricted two-form therefore has infinite rank at every nonconstant-curvature point whenever $(1-2\eta)\mathcal U_2\ne0$.

This argument applies to nonlinear constraints through their actual tangent maps. For example, we fix the area and choose the center convention
\begin{equation}
\begin{aligned}
 Q_0(\ee^{2\phi}-1)&=0,\\
 Q_1(\ee^{\phi}-1)&=0 .
\end{aligned}
\label{eq:areaCenter}
\end{equation}
The second condition fixes the dipole of the conformal scale. At finite amplitude these constraints have weights $\ee^{2\phi}$ and $\ee^\phi$ in their differentials. Replacing their tangent space by $P$ alone would miss both weights. Terms proportional to the differentials of the constraints pull back to zero and cannot affect Eq.~\eqref{eq:patch}.

At constant curvature the two-form vanishes at that point. This fact alone gives no primitive on a neighborhood containing metrics of varying curvature. On the whole section $c=0$ the canonical potential vanishes for centered cuts $\mathcal U_2=0$. Centering the coordinate labels by a passive change $u'=u-a_{\rm t}$ preserves the original result because $\chi'=(u'+a_{\rm t})v$ and $c'=a_{\rm t}v$. In particular
\begin{equation*}
 [(u'+a_{\rm t})^2]=[u'^2]+2a_{\rm t}L=\mathcal U_2 .
\end{equation*}
Setting $c'=0$ after this shift changes the family. This dependence on the shear at the time origin can be tested even on symmetric cuts. For $n=M_{\rm H}=0$ and a time-independent $c$ we have $[\chi^2]=2L\,c\cdot v+\mathcal U_2 v^2$. On fixed centered cuts Eq.~\eqref{eq:master} therefore gives
\begin{equation}
 \Omega_\eta=(2\eta-1)\kappa_g L
 \sphint\delta(c\cdot v)\wedge\delta\phi .
 \label{eq:offsetCurl}
\end{equation}
For example take a fixed supertranslation offset $c=-2\mathsf D\mathcal C$ on the flat family~\cite{FlanaganNichols:2024NonlinearBMSW}. Put $\mathcal C=aY_{\ell m}$ for $\ell\ge2$. At $\phi=0$ one has $v=0$ but $\delta_\sigma v=2\mathsf D\sigma$. With $\sigma=Y_{\ell m}$ and $\tau=1$ the canonical pairing is
\begin{equation*}
 \Omega_0(\sigma,1)=2\kappa_g La\,\lambda_\ell(\lambda_\ell-2).
\end{equation*}
The constant variation changes the area. This example isolates the effect of the offset when the area is free.

Within Eq.~\eqref{eq:cutoneform}, $\eta=1/2$ makes every such family isotropic on fixed constant cuts. Its potential is $\delta B_\Sigma$ even when the offset varies. Necessity for a prescription that works on all constant slabs follows already from Eq.~\eqref{eq:patch} on the section $c=0$. Freidel et al. selected the unit coefficient of their boundary Lagrangian by its large-$u$ behavior~\cite{Freidel:2021fxf}. With our orientation, Eq.~\eqref{eq:fopsCorner} gives the same coefficient from isotropy on finite constant slabs. The choice that reproduces the Barnich--Troessaert charge split in that family is $\alpha=-1$~\cite{Freidel:2021fxf}. The appearance of its kernel in Eq.~\eqref{eq:BTdifference} involves $\eta=0$ and does not equate the charge prescriptions. This criterion does not fix more general cut one-forms.

\subsection{Finite loops and cancellation between opposite signs}\label{subsec:vacuumLoopDiagnostic}

The local rank test and the circulation around one large loop carry different information. Take $\eta=0$, $\mathcal U_2\ne0$ and the axisymmetric family $\phi=aY_{20}+bY_{30}$. For $h_i=\partial_i\phi$ define the normalized curl and circulation by
\begin{equation}
\begin{aligned}
 \mathcal C_{23}&=\int dA_\gamma\,R
 (h_a\Deltahat h_b-h_b\Deltahat h_a),\\
 \mathcal W_{\rm loop}&=\int_0^A\dd a\int_0^B\dd b\,\mathcal C_{23}.
\end{aligned}
\label{eq:twoModeVacuumCurl}
\end{equation}
The counterclockwise integral of $\Theta_0$ around the rectangle is $\kappa_g\mathcal U_2\mathcal W_{\rm loop}$. Since $\lambda_3-\lambda_2=6$, the unconstrained curl is $6\int dA_\gamma\,Y_{30}RY_{20}$. Reflection in the equator makes it odd in $b$. Using $\int dA_\gamma Y_{20}Y_{30}^2=2\sqrt5/(15\sqrt\pi)$ gives
\begin{equation}
 \begin{aligned}
 \mathcal C_{23}(a,b)&=16\sqrt{\frac5\pi}\,b+O(ab,b^3),\\
 \mathcal W_{\rm loop}(A,B)&=8\sqrt{\frac5\pi}\,AB^2+O(A^2B^2,AB^4).
\end{aligned}
 \label{eq:vacuumCirculationSmallAmplitude}
\end{equation}
To compute the first correction we use $\int dA_\gamma\,Y_{20}^2Y_{30}^2=61/(132\pi)$. In $R$ the cross term is $-64abY_{20}Y_{30}$, so the coefficient of $A^2 B^2$ in $\mathcal W_{\rm loop}$ is $-488/(11\pi)$.

To implement Eq.~\eqref{eq:areaCenter} at finite amplitude we use the same rectangle in the independent coordinates and set
\begin{equation*}
 \begin{aligned}
 \phi&=w+k_0,\\
 w&=aY_{20}+bY_{30}+k_1Y_{10},\\
 \int dA_\gamma\,Y_{10}\ee^w&=0,\\
 k_0&=-\frac12\log\left(\frac1{4\pi}\int dA_\gamma\,\ee^{2w}\right).
\end{aligned}
\end{equation*}
The derivative of the dipole equation with respect to $k_1$ is strictly positive and the integral takes both signs as $k_1$ ranges over the real line. The two other dipoles vanish by axial symmetry. With $Y_a=Y_{20}$ and $Y_b=Y_{30}$, differentiating the constraints for $i=a,b$ gives
\begin{equation*}
 \begin{aligned}
 k_{1,i}&=-\frac{\int dA_\gamma\,Y_{10}Y_i\ee^w}
 {\int dA_\gamma\,Y_{10}^2\ee^w},\\
 k_{0,i}&=-\frac{\int dA_\gamma\,(Y_i+k_{1,i}Y_{10})\ee^{2w}}
 {\int dA_\gamma\,\ee^{2w}},\\
 h_i&:=\partial_i\phi=Y_i+k_{1,i}Y_{10}+k_{0,i}.
\end{aligned}
\end{equation*}
Using these $h_i$ in Eq.~\eqref{eq:twoModeVacuumCurl} defines $\mathcal C_{23}^{\rm con}$ and $\mathcal W_{\rm con}$. Since the compensators start at quadratic order and $[\Deltahat,2]=0$, both families have the same leading circulation.

The first difference can also be determined analytically. To second order, $k_0=-(a^2+b^2)/(4\pi)$ and $k_1=-ab\int dA_\gamma\,Y_{10}Y_{20}Y_{30}$. The two dipole contributions to the curl cancel at this order, while the area compensation contributes $-96ab/\pi$. Thus
\begin{equation*}
 \mathcal W_{\rm con}-\mathcal W_{\rm loop}
 =-\frac{24}{\pi}A^2B^2+O(A^3B^2+AB^4).
\end{equation*}
At $(A,B)=(0.1,0.07)$ the compensators at the far corner are $k_0=-0.0012079$ and $k_1=-0.0017312$. The curl decreases from $1.0480$ to $0.84311$ on imposing the constraints. The circulation decreases from $0.0042936$ to $0.0039306$, a reduction of $8.45\%$. The leading prediction is $0.0049453$. We checked the surface integrals against direct contour integrals with coefficients $-\tfrac12\int dA_\gamma\,v^2 h_i$ from Eq.~\eqref{eq:nonroundVacuumPotential}.

\begin{figure}[!htb]
 \centering
 \includegraphics[width=\linewidth]{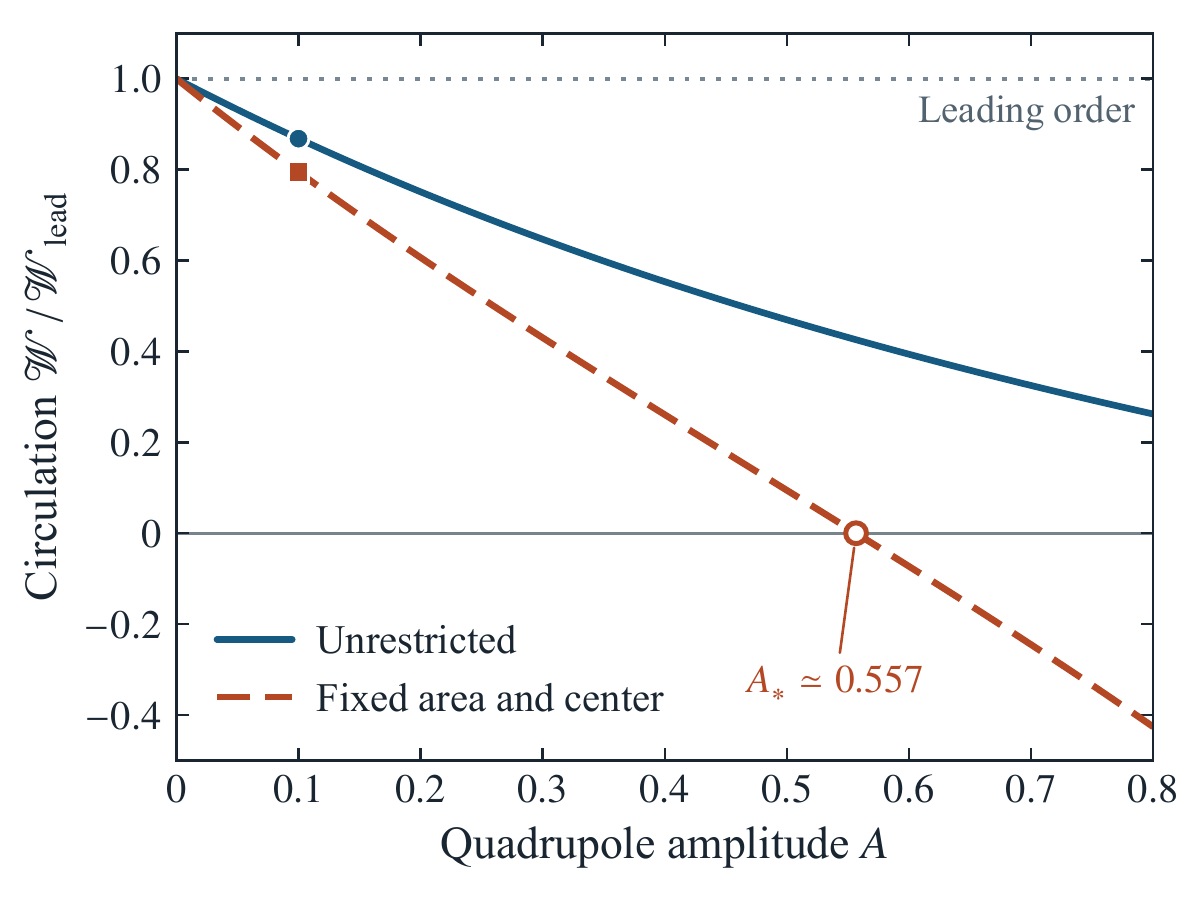}
 \caption{Cancellation in the vacuum circulation. The integrals for unrestricted and constrained sources are divided by the leading term $8\sqrt{5/\pi}\,AB^2$ at $B=0.7A$. The filled markers denote $(A,B)=(0.1,0.07)$ and the open circle marks the zero of the constrained circulation. The value at the origin is a limit. The common factor $\kappa_g\mathcal U_2$ has been removed.}
 \label{fig:loop}
\end{figure}

Figure~\ref{fig:loop} shows a qualitatively different outcome for larger rectangles. With $B=0.7A$, the constrained circulation passes through zero at $A\simeq0.556644$, where the constrained curl at the far corner is about $-7.84$. The unrestricted integral is still positive, $\mathcal W_{\rm loop}\simeq0.36315$. Imposing the area condition alone gives a nearby zero at $A\simeq0.542295$. Opposite signs inside the constrained rectangle cancel. The null result for that loop would therefore give an incorrect test of local integrability. Increasing the Gauss--Legendre orders from 32 to 96 in $\cos\theta$ and from 12 to 32 along each source direction leaves the quoted zero unchanged. The computation uses smooth positive metrics and does not assume positive scalar curvature everywhere.

\subsection{Changing the mass at fixed corner prescription}\label{subsec:coulombicSection}

To separate the part specific to the vacuum frame, compare Schwarzschild and Minkowski in the same frame on the same cuts. A fixed positive Schwarzschild mass parameter $m_\star$ in the original round frame gives $M_{\rm H}=m_\star\ee^{-3\phi}$~\cite{FlanaganNichols:2024NonlinearBMSW}. The shear remains $-u\Geroch$. The canonical angular aspect acquires $uD_A(m_\star\ee^{-3\phi})$, as required by the mass gradient in its evolution equation. All shear and corner terms cancel in the difference. For any constant cuts,
\begin{equation}
\begin{aligned}
 \Theta_\eta^{m_\star}-\Theta_\eta^{\rm vac}&=\delta S_{m_\star},\\
 S_{m_\star}&=-a_g\int dA_\gamma(\ee^{-\phi}-1),\\
 a_g&=8\kappa_g Lm_\star .
\end{aligned}
\label{eq:coulombicPrimitive}
\end{equation}
The mass term therefore leaves the vacuum curl unchanged even on asymmetric slabs. For centered cuts the displayed primitive describes the whole response on this section. Holding the transformed mass aspect fixed would give a different derivative.

In the $dA_\gamma$ pairing the relative momentum is $a_g\ee^{-\phi}$ and its derivative is multiplication by $-a_g\ee^{-\phi}$. To restrict to Eq.~\eqref{eq:areaCenter}, write $\phi=\psi+a[\psi]$ where $P\psi=\psi$ and $Pa=0$. The constraint derivative in the low modes is invertible at zero, giving
\begin{equation*}
 a[\psi]=-Q_0(\psi^2)-\tfrac12Q_1(\psi^2)+O(\psi^3).
\end{equation*}
The direct Hessian contributes $-a_g$ for each unit tangent. The background momentum paired with the area compensation adds $-2a_g$, while the dipole has zero mean. Hence
\begin{equation}
 \begin{aligned}
 S_{m_\star}[\psi+a[\psi]]&=-\frac{3a_g}{2}\int_{\sphere}dA_\gamma\,\psi^2+O(\psi^3),\\
 K_{m_\star}^{\rm shape}[0]&=-3a_g\,\mathbf 1_{P}.
\end{aligned}
 \label{eq:coulombicShapeHessian}
\end{equation}
The constrained derivative is locally invertible on $PH^s$ for $s>1$ by continuity. A scalar term $j_0\int dA_\gamma\,\phi$ added to the primitive would change this eigenvalue to $-3a_g-2j_0$ without changing the ambient Hessian. This sensitivity to the ensemble is absent from the curl.

For antipodally even $\psi$ the dipole constraint holds automatically. With $\langle f\rangle_\gamma=(4\pi)^{-1}\int dA_\gamma f$ we obtain
\begin{equation}
 \begin{aligned}
 \phi_\psi&=\psi-\frac12\log\langle\ee^{2\psi}\rangle_\gamma,\\
 \mathcal H[\psi]&=\langle\ee^{2\psi}\rangle_\gamma^{\frac12}
 \langle\ee^{-\psi}\rangle_\gamma,\\
 S_{m_\star}^{\rm even}[\psi]&=-4\pi a_g(\mathcal H[\psi]-1).
\end{aligned}
 \label{eq:coulombicFiniteEvenShape}
\end{equation}
Write $\langle f\rangle_{k\psi}=\langle f\ee^{k\psi}\rangle_\gamma/\langle\ee^{k\psi}\rangle_\gamma$ and denote the corresponding variance by $\operatorname{Var}_{k\psi}$. The second derivative of $\mathcal H$ divided by $\mathcal H$ is the second derivative of $\log\mathcal H$ plus the square of its first derivative. Thus
\begin{equation}
 \ShapeHessian
   {D^2 S_{m_\star}^{\rm even}[\psi](h,h)}
   {-4\pi a_g\mathcal H[\psi]}
   {(\langle h\rangle_{2\psi}-\langle h\rangle_{-\psi})^2}
   {2\operatorname{Var}_{2\psi}(h)+\operatorname{Var}_{-\psi}(h)}
\label{eq:coulombicFiniteShapeHessian}
\end{equation}
Both variances are positive on every nonzero even tangent of zero mean. Strict concavity holds globally in these shape coordinates for this primitive. It concerns the dependence on a boundary source and has no implication for dynamical stability.

\begin{table}[!htbp]
 \centering
 \begin{tabular}{ccc}
  \toprule
  $\epsilon$ & $S_{m_\star}^{\rm even}/a_g$ & $-S_{m_\star}^{\rm even\,\prime\prime}/(3a_g)$ \\
  \midrule
  $0$   & $0$          & $1$ \\
  $0.1$ & $-0.015097$  & $1.0206$ \\
  $0.3$ & $-0.13795$   & $1.0773$ \\
  $0.5$ & $-0.39031$   & $1.1555$ \\
  \bottomrule
 \end{tabular}
\caption{Coulombic response at fixed area and center. The deformation is $\psi=\epsilon Y_{20}$, and primes denote derivatives with respect to $\epsilon$. The common mass and time scale is $a_g$ in Eq.~\eqref{eq:coulombicPrimitive}.}
\label{tab:coulombicFiniteShape}
\end{table}

For the normalized $Y_{20}$ positive at the poles, the cubic and quartic angular moments are $\sqrt5/(7\sqrt\pi)$ and $15/(28\pi)$, respectively. Products of two quadratic averages cancel between the two factors in $\mathcal H$, yielding
\begin{equation*}
 \begin{aligned}
 S_{m_\star}^{\rm even}[\epsilon Y_{20}]&= -a_g\left(\frac32\epsilon^2
 +\frac{\sqrt5}{14\sqrt\pi}\epsilon^3
 +\frac{45}{224\pi}\epsilon^4\right)
 \\&\quad +O(\epsilon^5).
\end{aligned}
\end{equation*}
The cubic term distinguishes opposite signs of the deformation. Table~\ref{tab:coulombicFiniteShape} evaluates the unexpanded angular averages. At $\epsilon=0.5$ the magnitude of the directional Hessian exceeds its round value by $15.6\%$.

\section{Angle-dependent cuts and moving clocks}\label{sec:moving}

\subsection{The extra terms at a graph cut}\label{subsec:movingcuts}

The time integration used in Eq.~\eqref{eq:master} need not commute with angular differentiation for nonconstant limits. A second distinction arises when the limits themselves depend on the fields. Let the cuts be graphs $u=U_\pm(x)$ with $U_+>U_-$. We write $[X]_U=X(U_+,x)-X(U_-,x)$, and $\int_U$ denotes the time integral between the graphs. We evaluate the density in Eq.~\eqref{eq:finiteBrownYorkPotential}, with all field variations in the integrand taken at fixed $u$. This prescription does not yet add an independent canonical pair for the embeddings.

For a time-dependent symmetric tracefree tensor $B$ define
\begin{equation}
 \mathcal L_U[B]=\Jphi\left[\int_U B\,\dd u\right]
 -\int_U\Jphi[B]\,\dd u .
 \label{eq:edge}
\end{equation}
Applying the Leibniz rule to $H$ twice gives a local expression at the endpoints,
\begin{equation}
\begin{aligned}
 \mathcal L_U[B]=2\ee^{-\phi}\bigl[&
 2(\Dhat_A B^{AB})\Dhat_B U
 +B^{AB}\Dhat_A\Dhat_B U
 \\& +\dot B^{AB}\Dhat_A U\Dhat_B U\bigr]_U .
\end{aligned}
\label{eq:leibniz}
\end{equation}
The derivative of $B$ inside the bracket is taken before evaluating on the graph. In particular, $\mathcal L_U$ can be nonzero even when the cut embeddings are held fixed in field space.

To extend the proof of Eq.~\eqref{eq:master}, apply Eq.~\eqref{eq:Jdefinition} to the time integral of $B=un-\chi$ in Eq.~\eqref{eq:product}. This gives Eq.~\eqref{eq:edge} in addition to the previous bulk terms. Separately, moving the variation through the time integral of $v\cdot\chi$ subtracts the value of that scalar at each moving endpoint. With $B_\Sigma$ and $\Theta_{\rm rad}$ now integrated between the graphs, the result is
\begin{equation}
\begin{aligned}
 \Theta_\eta={}&\Theta_{\rm rad}+\delta B_\Sigma
 \\& +\kappa_g\int dA_\gamma\left\{
 p_U\,\delta\phi-[(v\cdot\chi)\delta U]_U\right\},\\
 p_U={}&8\ee^{2\phi}[uM_{\rm H}]_U+(\eta-\tfrac12)[\chi^2]_U
 \\& +\int_U u n^2\,\dd u+\mathcal L_U[un-\chi].
\end{aligned}
\label{eq:graph}
\end{equation}
In taking another variation, each integral of a one-form density $\theta_u$ contributes $\int_U\delta\theta_u\,\dd u+[\delta U\wedge\theta_u]_U$. Eqs.~\eqref{eq:leibniz} and \eqref{eq:graph} distinguish this change of integration domain from the angular correction. They also explain why discarding a total derivative in an infinite-time computation can change a finite-cut comparison.

We can now decide which fixed graph pairs admit the same vacuum prescription as constant cuts. Set $c=0$ and fix the two graphs independently of $\phi$. Write $m(x)=U_+^2-U_-^2$. The corner coefficient $\eta=1/2$ cancels the shear square, but the last term of $p_U$ is now
\begin{equation*}
 \mathcal L_U[-uv]=-\tfrac12\{\Jphi[mv]-m\Jphi[v]\}.
\end{equation*}
In particular, a single constant coefficient of the shear corner need not remove the vacuum curl for general graphs.

The obstruction can be classified directly, without a derivative expansion in the shape of the cuts. Integrate the raw density on this section, discarding the exact term $\kappa_g\delta\int dA_\gamma\,m v^2/4$. The remainder is
\begin{equation}
\begin{aligned}
 \Theta_\eta^{\rm vac}&\simeq-\tfrac{\kappa_g}{2}
 \int dA_\gamma\,m\,\mathscr F_\eta\,\delta\phi,\\
 \mathscr F_\eta&=2(1-\eta)v^2-\Deltahat R .
\end{aligned}
\label{eq:weightedvac}
\end{equation}
Here $\simeq$ denotes equality up to a scalar variation for fixed $m$. If $D_\phi\mathscr F_\eta$ denotes the linearization, its fourth-order part is the self-adjoint operator $-2\Deltahat\ee^{-2\phi}\Deltahat$. The rest has order at most two, since $\delta R=2\ee^{-2\phi}\Deltahat\delta\phi-2R\delta\phi$. The skew operator in the weighted response is
\begin{equation*}
 m D_\phi\mathscr F_\eta-(D_\phi\mathscr F_\eta)^\dagger m .
\end{equation*}
It has a third-order part $-2[m,\Deltahat\ee^{-2\phi}\Deltahat]$ whose principal symbol is proportional to $\ee^{-2\phi}(\xi\cdot\Dhat m)|\xi|^2$. No value of $\eta$ can cancel this term where $\Dhat m\ne0$. The operator has infinite rank there. On each of arbitrarily many disjoint subpatches one can choose a test function with nonzero image supported in the same subpatch. Restriction to a finite-codimension tangent space removes at most finitely many dimensions from this rank.

Thus vanishing of the two-form on all conformal tangents at a background requires constant $m$. For constant $m$, Eq.~\eqref{eq:vacuumPotentialCurl} applies with $\mathcal U_2=m$, and vanishing is equivalent to $m=0$, $\eta=1/2$ or constant $R$. In particular, tilted cuts can give a nonzero two-form already at the round sphere. This conclusion uses the specified density and the corner family in Eq.~\eqref{eq:cutoneform}.

For a concrete example let $U_\pm=m/(2L)\pm L/2$ with $m=m_0+\epsilon Y_{10}$. At $\phi=0$ the linearization of $\mathscr F_\eta$ is $-2\mathcal O$ for all $\eta$. Thus
\begin{equation}
\begin{aligned}
 \kappa_g^{-1}\Omega_\eta^{\rm vac}(\sigma,\tau)
 &=\sphint \tau[m,\mathcal O]\sigma,\\
 \kappa_g^{-1}\Omega_\eta^{\rm vac}(Y_{20},Y_{30})
 &=-96\epsilon\sphint Y_{10}Y_{20}Y_{30}.
\end{aligned}
\label{eq:tilted}
\end{equation}
The product integral is nonzero. Both tangents preserve area and center to first order. A dipole in the midpoint of the interval couples the quadrupole and octupole even when the duration is constant.

The obstruction specifies which extra information a more general corner would need. If angular derivatives of the embeddings are allowed, consider the one-form
\begin{equation}
 \beta_U=\kappa_g\sphint\left\{
 \mathcal L_U[\chi]\delta\phi+[(v\cdot\chi)\delta U]_U\right\}.
 \label{eq:graphCorner}
\end{equation}
It is local at the cuts by Eq.~\eqref{eq:leibniz} and vanishes for fixed constant cuts. Adding it to $\Theta_{1/2}$ leaves only $\mathcal L_U[un]$ from the angular correction and cancels the endpoint motion term. In particular,
\begin{equation}
 \left.(\Theta_{1/2}+\beta_U)\right|_{n=M_{\rm H}=0}
 =\delta B_\Sigma .
 \label{eq:graphExact}
\end{equation}
This holds also for varying embeddings and time-independent shear offsets. The modification changes the symplectic form. Exactness on this family alone establishes neither a unique corner nor its covariance under changes of the Bondi frame.

\subsection{A waveform transported with the cuts}\label{subsec:nonroundProfiles}

We return to the original $\Theta_\eta$. To identify which scale variation measures the energy moment, compare a variation at fixed $c$ with a symmetry that moves both the waveform and the cuts. Recall that a dressed supertranslation with fixed round label $t$ has spacetime parameter $f=\ee^\phi t$. Its action follows from the conformal Hessian identity
\begin{equation*}
 \ee^{-\phi}\{2D_{\langle A}D_{B\rangle}f+f\Geroch_{AB}\}
 =2\mathsf D_{AB}t .
\end{equation*}
In the BMSW conventions a supertranslation acts on $C$ by $f\dot C-2(DDf)^{\TF}$. A pure Weyl transformation with $\delta_\sigma\phi=\sigma$ has time component $-u\sigma$~\mbox{\cite{Freidel:2021fxf,FlanaganNichols:2024NonlinearBMSW}}. In dressed variables these actions are
\begin{equation}
\begin{aligned}
 X_t c&=f n-2\mathsf D t, & X_t U_\pm&=-f,\\
 X_\sigma c&=-u\sigma n, & X_\sigma U_\pm&=\sigma U_\pm .
\end{aligned}
\label{eq:pureweylradiation}
\end{equation}
Hence the radiative potential on $X_\sigma$ supplies exactly the negative of the first moment in Eq.~\eqref{eq:graph}. The mass, shear, angular and embedding terms still have to be evaluated. This cancellation concerns a contraction of the potential. It leaves Eq.~\eqref{eq:mixed} intact.

A family that realizes both transformations uses a clock $y=\ee^{-\phi}u+\mathcal C(x)$ with constant endpoint readings $y_\pm$. Let $\mathscr F_a$ be dimensionless profiles satisfying $\mathscr F_a(y_-)=0$, $\mathscr F_a(y_+)=b_a$ and $\mathscr F'_a(y_\pm)=\mathscr F''_a(y_\pm)=0$. For round tracefree tensors $T^a$ set
\begin{equation}
\begin{aligned}
 U_\pm&=\ee^\phi(y_\pm-\mathcal C),\\
 c&=-2\mathsf D\mathcal C+\sum_a\mathscr F_a(y)T^a,\\
 n&=\ee^{-\phi}\sum_a\mathscr F'_a(y)T^a .
\end{aligned}
\label{eq:nonroundProfileFamily}
\end{equation}
Varying $\mathcal C$ by $t$ or $\phi$ by $\sigma$ at fixed profiles gives Eq.~\eqref{eq:pureweylradiation}. Write $T^\Delta=[c]_U=\sum_a b_a T^a$. To track the memory and the profile dependence separately, introduce
\begin{equation}
\begin{aligned}
 I_{ab}&=\int_{y_-}^{y_+}\mathscr F'_a\mathscr F'_b\,\dd y,\\
 J_{ab}&=\int_{y_-}^{y_+}y\mathscr F'_a\mathscr F'_b\,\dd y,\\
 L_{ab}&=\int_{y_-}^{y_+}\mathscr F'_a\mathscr F_b\,\dd y.
\end{aligned}
\label{eq:profileTemporalMatrices}
\end{equation}
Here $I$ is a positive semidefinite Gram matrix and $L_{ab}+L_{ba}=b_a b_b$. The respective contractions of $I$ and $J$ with $T^a\cdot T^b$ are $\mathscr E$ and $\mathscr J$, with repeated profile indices summed. Direct time integration gives
\begin{equation*}
\begin{aligned}
 \ee^\phi\int_U n^2\dd u&=\mathscr E,\\
 \int_U u n^2\dd u&=\mathscr J-\mathcal C\mathscr E=:Z .
\end{aligned}
\end{equation*}
At fixed $u$, $\delta y=\delta\mathcal C-(y-\mathcal C)\delta\phi$. The shift of the argument therefore contributes $\mathscr E\,\delta\mathcal C-Z\,\delta\phi$ to the time integral of $n\cdot\delta c$. After integrating the Hessian of $\delta\mathcal C$ by parts and separating the symmetric part of $L$, we find
\begin{equation}
\begin{aligned}
 \frac{\Theta_{\rm rad}}{\kappa_g}
 &=-\int dA_\gamma(p_{\rm full}\,\delta\mathcal C+Z\,\delta\phi)\\
 &\quad+\int dA_\gamma\, A_{ab}T^a\cdot\delta T^b\\
 &\quad+\tfrac14\delta\int dA_\gamma (T^\Delta)^2,\\
 A_{ab}&=\tfrac12(L_{ab}-L_{ba}),\\
 p_{\rm full}&=2H(T^\Delta)-\mathscr E .
\end{aligned}
\label{eq:nonroundProfilePotential}
\end{equation}
Inserting Eq.~\eqref{eq:nonroundProfilePotential} into Eq.~\eqref{eq:graph} removes $Z$ from the combined scale coefficient. Keeping the radiative contribution $-\kappa_g Z$ alone would therefore attribute the wrong response to the family. If the scale momentum is left independent on an auxiliary chart, that contribution is a shift of the auxiliary momentum. The on-shell cancellation uses the mass equation.

\subsection{Which charge is fixed by the profile?}\label{subsec:nonroundMassBalance}

The offset momentum has a separate check. On each graph $n=\dot n=0$, so the angular derivatives of the endpoint values imply $(\Dhat_A n)|_{U_\pm}=0$ at fixed $u$. Eq.~\eqref{eq:leibniz} then gives $\mathcal L_U[n]=0$. Integrating Eq.~\eqref{eq:nonroundDressedMassEquation} yields
\begin{equation}
 8\ee^{3\phi}[M_{\rm H}]_U=2H(T^\Delta)-\mathscr E=p_{\rm full}.
 \label{eq:nonroundProfileMassBalance}
\end{equation}
In particular $\int dA_\gamma\,p_{\rm full}=-\int dA_\gamma\,\mathscr E$. The monopole encodes the mass loss even if the allowed offsets have no translation harmonics. A cut intersecting nonzero News would require the angular term in Eq.~\eqref{eq:leibniz} and the appropriate angular component of the charge current~\cite{RignonBret:2024}.

For a constant cut the improved charge is $Q_t^{\rm H}=(4\pi G_4)^{-1}\int dA_q\, f M_{\rm H}$. Its relation to the Noetherian supertranslation charge $Q_f^{\rm N}=(8\pi G_4)^{-1}\int dA_q\, f\Energy$ of Freidel et al.~\cite{Freidel:2021fxf} follows from Eq.~\eqref{eq:MH},
\begin{equation}
\begin{aligned}
 Q_t^{\rm H}&=2Q_f^{\rm N}-4\kappa_g\int dA_q\,U^AD_A f
 \\&\quad -\kappa_g\int dA_q\, f C_{AB}\Geroch^{AB}.
\end{aligned}
\label{eq:hamiltonianNoetherianImprovement}
\end{equation}
For $\phi=0$ and $t=1$ the improved charge decreases by $\kappa_g\int dA_\gamma E$. On the graphs in Eq.~\eqref{eq:nonroundProfileFamily} the angular current vanishes because the News and its fixed-$u$ angular divergence vanish there~\cite{RignonBret:2024}. Thus $\kappa_g\int dA_\gamma\,t p_{\rm full}$ is the difference of supermomenta by Eq.~\eqref{eq:nonroundProfileMassBalance}. We restrict $\mathcal C,t$ to $P$ from here on and write $p=Pp_{\rm full}$. On the fixed-metric radiative family $X_t\mathcal C=t$ has Hamiltonian $\kappa_g\int dA_\gamma\,tp$ with $\iota_X\Omega=\delta Q$. It is a charge difference. The initial mass is independent data.

If $t$ is held fixed while $\phi$ varies, one must retain $\delta f=f\delta\phi$. For fixed constant cuts, integration by parts in $\Omega_{\rm rad}=\delta\Theta_{\rm rad}$ gives
\begin{equation}
\begin{aligned}
 \iota_{X_t}\Omega_{\rm rad}&=\delta H_t+\kappa_g\int dA_\gamma
 [f n\cdot\delta c]
 \\&\quad +\kappa_g\int dA_\gamma E\,\delta f,\\
 H_t&=\kappa_g\int dA_\gamma\{2tH([c])-fE\}.
\end{aligned}
\label{eq:softfluxcontraction}
\end{equation}
The term proportional to $E\,\delta f$ cancels the variation of $f$ inside $H_t$. Equivalently the lift to an independent scale pair $\delta\Pi^{\rm aux}_\phi\wedge\delta\phi$ has $X_t\Pi^{\rm aux}_\phi=-\kappa_g fE$. This lift cancels the parameter term but leaves the displayed endpoint variation. It does not determine the reduced brackets of a boundary problem with constraints~\mbox{\cite{Campiglia:2024pbn,CiambelliFreidelLeigh:2026NullPhaseSpace}}.

\section{Inverting the charge for a prescribed waveform}\label{sec:characteristic}

\subsection{An electric transition and the nonlinear inverse}\label{subsec:radiativeInverse}

Eq.~\eqref{eq:mixed} rules out recovering a general waveform from the leading cut fields. There is a more limited inverse question for a fixed profile. Can one prescribe the higher supertranslation harmonics of the mass change and solve for the electric displacement memory? The usual balance law relates the memory to the mass change and the energy flux~\cite{Strominger:2014pwa}. Here the unknown memory also sets the amplitude of the flux.

Take one profile $\mathscr F$ in Eq.~\eqref{eq:nonroundProfileFamily}, increasing from zero to one, and set $T=\mathsf D\mathcal N_0$, where $P\mathcal N_0=\mathcal N_0$. Define $I_{\mathscr F}=\int (\mathscr F')^2\dd y$. The projected charge density and the radiative two-form at fixed $\phi$ are
\begin{equation}
\begin{aligned}
 p&=\mathcal O\mathcal N_0-I_{\mathscr F}P(T^2),\\
 \Omega_{\rm rad}&=\kappa_g\int dA_\gamma\,
 \delta\mathcal C\wedge\delta p .
\end{aligned}
\label{eq:radiativeProfileCharge}
\end{equation}
This is the two-form restricted to the profile family. Only $\ell\ge2$ charges are prescribed independently. With $\mathcal C=2p_{\rm cut}$ and $p=4\epsilon_L$ its normalization becomes $(4\pi G_4)^{-1}\int dA_\gamma\,\delta p_{\rm cut}\wedge\delta\epsilon_L$. The map from a finite null geometry to infrared variables in the absence of spin-two radiation uses an additional geometric identification~\cite{Ciambelli:2026finite}. The equality of normalizations by itself does not identify $\epsilon_L$ with a geometric area.

To see the effect of the projection, prescribe $\mathcal N_0=aY_{20}$. The identity $T^2=45a^2(1-\cos^2\theta)^2/(8\pi)$ gives
\begin{equation}
 \begin{aligned}
 p&= \left(24a+\frac{12\sqrt5}{7\sqrt\pi}I_{\mathscr F}a^2\right)Y_{20}
 \\&\quad -\frac{6}{7\sqrt\pi}I_{\mathscr F}a^2Y_{40}.
\end{aligned}
 \label{eq:radiativeProfileQuadrupole}
\end{equation}
The monopole omitted from $p$ gives $\int dA_\gamma\,\ee^{3\phi}[M_{\rm H}]_U=-3I_{\mathscr F}a^2/2$. A pure memory quadrupole therefore produces degree four in the charge and a mass loss. To prescribe a pure charge quadrupole we must compensate this angular mixing.

Put $h=\mathcal O^{-1}p$ and $\mathcal B(f,g)=\mathcal O^{-1}P(\mathsf D f\cdot\mathsf D g)$. The inversion and its expansion through cubic order read
\begin{equation}
 \begin{aligned}
 \mathcal N_0&= h+I_{\mathscr F}\mathcal B(\mathcal N_0,\mathcal N_0),\\
 \mathcal N_0&= h+I_{\mathscr F}\mathcal B(h,h)
 \\&\quad +2I_{\mathscr F}^2\mathcal B\bigl(h,\mathcal B(h,h)\bigr)
 +O(I_{\mathscr F}^3\|h\|^4).
\end{aligned}
 \label{eq:radiativeMomentumInverse}
\end{equation}
For $s>1$, $\mathcal O:PH^{s+4}\to PH^s$ is an isomorphism and $H^{s+2}$ is an algebra. Thus $\|\mathcal B(f,g)\|_X\le K_s\|f\|_X\|g\|_X$ in $X=PH^{s+4}$. If $\rho=4 I_{\mathscr F}K_s\|h\|_X<1$, the right side of the first line maps the closed ball of radius $2\|h\|_X$ into itself with Lipschitz constant at most $\rho$. The homogeneous coefficients are bounded by the Catalan recurrence for the quadratic iteration. Using the bound $4^k$ on the $k$th Catalan number gives a tail at most $\|h\|_X\rho^3/(1-\rho)$ after cubic order. This proves local analyticity for a specified history.

The angular coefficients follow by applying the product rule twice to $\Deltahat(Y_aY_b)$ and commuting derivatives with the unit-sphere Ricci tensor. With $G_{cab}=\int dA_\gamma Y_cY_aY_b$ and $S_{cab}=\lambda_a+\lambda_b-\lambda_c$, subtracting the trace gives
\begin{equation}
\begin{aligned}
 &\int dA_\gamma\,Y_c\mathsf D_{AB}Y_a\mathsf D^{AB}Y_b
 \\&\qquad=\frac{S_{cab}(S_{cab}-2)-2\lambda_a\lambda_b}{4}\,G_{cab}.
 \end{aligned}
 \label{eq:radiativeTensorGaunt}
\end{equation}
For $p=24aY_{20}$, Eqs.~\eqref{eq:radiativeMomentumInverse} and \eqref{eq:radiativeTensorGaunt} give
\begin{equation}
 \begin{aligned}
 \mathcal N_0&= aY_{20}
 +I_{\mathscr F}a^2\biggl(-\frac{\sqrt5}{14\sqrt\pi}Y_{20}
 +\frac{1}{420\sqrt\pi}Y_{40}\biggr)\\
 &\quad{}+I_{\mathscr F}^2a^3\biggl(\frac3{56\pi}Y_{20}
 -\frac{\sqrt5}{2310\pi}Y_{40}
 \\&\phantom{+I_{\mathscr F}^2a^3\biggl(}
 +\frac{\sqrt{65}}{560560\pi}Y_{60}\biggr)
 +O(I_{\mathscr F}^3a^4).
\end{aligned}
 \label{eq:prescribedQuadrupoleMemory}
\end{equation}
The induced degree-four and degree-six components cancel the corresponding energy harmonics through this order. The inverse depends on $I_{\mathscr F}$. For a transition of duration $T_u=y_+-y_-$, Cauchy--Schwarz gives $I_{\mathscr F} T_u\ge1$. Endpoint stationarity excludes the constant derivative that saturates this bound, but smooth tapers can approach it. In $s=(y-y_-)/T_u$ the quintic $10s^3-15s^4+6s^5$ gives $10/7$, whereas $35s^4-84s^5+70s^6-20s^7$ gives $700/429$. Thus specifying the charge and the duration alone leaves a history dependence even for one tensor polarization.

For the quintic at $a/T_u=0.2$ we solved the unexpanded equation on even axisymmetric harmonics by fixed-point iteration and checked the result with Newton iteration. Table~\ref{tab:inverse} shows the convergence of the residual, evaluated before spectral projection on an independent 192-point Gauss--Legendre grid. Increasing $\ell_{\max}$ from 16 to 32 and the angular order from 48 to 128 leaves the first three coefficients unchanged to the quoted precision. In units of $T_u$ these are $0.19511154$, $7.20677\times10^{-5}$ and $6.79013\times10^{-8}$. The quadrupole falls $2.44\%$ below its linear value. This calculation checks a local branch and supplies no evidence for global uniqueness.

\begin{table}[!htbp]
\centering
\begin{tabular}{rcc}
\toprule
$\ell_{\max}$ & angular order & $\|\mathcal O\mathcal N_0-I_{\mathscr F}P(T^2)-p\|_2/T_u$\\
\midrule
6 & 24 & $3.94\times10^{-7}$\\
10 & 32 & $3.10\times10^{-12}$\\
20 & 64 & $5.46\times10^{-15}$\\
\bottomrule
\end{tabular}
\caption{Convergence of the memory inverse. The norm uses the full round measure and includes harmonics outside the retained even subspace. The prescribed charge is $24aY_{20}$ with $a/T_u=0.2$.}
\label{tab:inverse}
\end{table}

\subsection{Independent radiation at prescribed charge}\label{subsec:hardProfiles}

The inverse changes if the radiation contains additional independent time profiles. To keep this dependence visible, center the interval in $y$ and choose the following three profiles with $s=y/T_u+1/2$,
\begin{equation*}
 \begin{aligned}
 f_0(s)&=10s^3-15s^4+6s^5,\\
 f_E(s)&=64s^3(1-s)^3\left[(2s-1)^2-\frac1{13}\right],\\
 f_O(s)&=64s^3(1-s)^3(2s-1),\\
 \mathscr F_a(y)&=f_a(s).
\end{aligned}
\end{equation*}
The indices $E,O$ refer to time parity. Only $f_0$ changes the memory. All three have vanishing first and second derivatives at the ends. We evaluate the mass equation from inside the interval. With constant extensions the profiles are $C^2$. Across a graph, second angular derivatives of $n$ can jump, but the continuous first derivatives preclude a surface delta function. Polynomial integration yields
\begin{equation}
 \renewcommand{\arraystretch}{1.22}
 \begin{aligned}
 L&=\begin{pmatrix}\frac12&0&0\\0&0&\frac{4096}{83655}\\
 0&-\frac{4096}{83655}&0\end{pmatrix},\\
 I&=\frac1{T_u}\begin{pmatrix}
 \frac{10}{7}&0&\frac{128}{231}\\
 0&\frac{32768}{117117}&0\\
 \frac{128}{231}&0&\frac{6144}{5005}
 \end{pmatrix},\\
 J&=\begin{pmatrix}
 0&\frac{128}{3003}&0\\
 \frac{128}{3003}&0&\frac{8192}{117117}\\
 0&\frac{8192}{117117}&0
 \end{pmatrix}.
\end{aligned}
 \label{eq:threeProfileMatrices}
\end{equation}
The subtraction in $f_E$ sets $A_{0E}=0$, and parity gives $A_{0O}=0$. The two tensors with zero memory therefore form their own pair in the radiative two-form, with coefficient $2\kappa_g L_{EO}$. The nonzero overlap $I_{0O}$ allows the odd profile to change the charge through interference with the memory profile.

Set $T^0=\mathsf D\mathcal N_0$ and allow $T^E,T^O\in H^{s+2}$ to have either angular polarization. At zero amplitude the derivative of $P[\,\mathcal O\mathcal N_0-\mathscr E\,]$ with respect to $\mathcal N_0$ remains $\mathcal O$. The implicit function theorem gives a local solution $\mathcal N_0[p,T^E,T^O]$. At fixed metric one can therefore vary a nondegenerate pair of radiation modes at prescribed higher charge. The term $I_{0O}$ explains why such a variation need not keep the memory fixed.

For a nonround example, take $T_u=1.3$, $\phi=0.12Y_{20}+0.05Y_{30}$, $\mathcal C=0.08Y_{20}-0.02Y_{40}$, $T^0=\mathsf D(0.18Y_{20}+0.03Y_{30})$, $T^E=\mathsf D(0.07Y_{30})$ and $T^O=\mathsf D(0.04Y_{40})$, with dimensional amplitudes in one common length unit. In these units the integrated News square is $\int dA_\gamma\,\mathscr E=0.82182$. The balance in Eq.~\eqref{eq:nonroundProfileMassBalance} then gives the weighted mass change $\int dA_\gamma\,\ee^{3\phi}[M_{\rm H}]_U=-0.10273$, equal to minus one eighth of the integrated News square. The memory, profiles with zero memory and conformal factor thus enter the same charge balance while remaining independent data. The mass change is measured relative to the initial Coulombic state.

\section{What a boundary action must reproduce}\label{sec:sakharov}

A nonclosed slab response cannot be the full variation of a scalar on-shell action on the same family of data. The variational principle on a bounded region includes the caps and the joints, with terms depending on the causal character and normalizations of the faces~\mbox{\cite{Hayward:1993my,JubbEtAl:2017,ParattuEtAl:2016,Lehner:2016vdi}}. Null conservation laws and the choice of polarization determine which of these terms enter the symplectic potential~\mbox{\cite{HopfmullerFreidel:2017,HopfmullerFreidel:2018,Freidel:2020xyx,Adamo:2026wyb}}. For example, an area polarization at a joint of a timelike face with a cap gives $-(8\pi G_4)^{-1}\int_C\zeta\,\delta\sqrt{\sigma_C}$ for one orientation, where $\zeta$ is the boost angle and $\sigma_C$ the induced metric determinant. Its derivative pairs area with boost. This contribution and the graph terms in Eq.~\eqref{eq:graph} arise from different variations.

Suppose a differentiable on-shell action on a common solution family gives $\delta S_{\rm on}=\Theta_\eta+\Theta_{\rm rest}$. Here $\Theta_{\rm rest}$ includes any difference between the chosen potential and the actual current on the null face. Commuting variations require
\begin{equation}
 \delta\Theta_{\rm rest}=-\Omega_\eta .
 \label{eq:completeBoundaryCurl}
\end{equation}
On the Minkowski section with constant cuts, a change in the shear corner suffices for this condition. On the radiating family the right side includes $-\kappa_g\int dA_\gamma\,hk$ on $(V_k,X_h)$. No functional of the matched leading cut fields alone can supply that two-form. A completion that admits both variations must retain additional information, for instance through cap data. A boundary condition excluding $V_k$ or $X_h$ would pose a different problem.

Equality of the currents requires a separate check. The timelike Brown--York variation uses the induced metric~\cite{Brown:1992br}. At a null boundary the corresponding variation uses intrinsic Carrollian data~\cite{ChandrasekaranEtAl:2022NullBrownYork}. Large-radius and stretched-horizon constructions relate these descriptions~\mbox{\cite{Freidel:2022bai,Freidel:2022vjq,Freidel:2024qcf,Ciambelli:2025anh}}. To specify what a match of the shear currents tests, consider a large constant-radius cylinder. Assume for this comparison only that $R[q]$ has a positive lower bound and the subleading coefficients are uniformly bounded. Then $g^{rr}=2\BondiF\ee^{-2\BondiBeta}>0$ at sufficiently large radius. The null calculation needs no such curvature restriction.

Let $h$ denote the induced metric and $K_{ij}=\Lie_{n_{\rm out}}h_{ij}/2$ the extrinsic curvature with outward unit normal. For a variation of the lower metric the bare momentum has the sign $\pi^{ij}=-\sqrt{|h|}(K^{ij}-Kh^{ij})/(16\pi\GR)$. Put $\ell=\partial_u+\BondiU^A\partial_A$. Projecting the normal derivative onto the angular directions gives
\begin{equation*}
 K_{AB}=\frac{\ee^{-\BondiBeta}}{2}
 \left(\sqrt{2\BondiF}\,\partial_rg^{(4)}_{AB}
 -\frac{\Lie_\ell g^{(4)}_{AB}}{\sqrt{2\BondiF}}\right).
\end{equation*}
The time derivative gives $-r\NB_{AB}/(2\sqrt{2\BondiF})$ at leading order. With $\sqrt{|h|}=\ee^{\BondiBeta}\sqrt{2\BondiF}\,r^2\sqrt q$ and $\delta h_{AB}=r\delta C_{AB}+O(1)$ at fixed $q$, the finite shear term is
\begin{equation}
 \left.\pi^{AB}\delta h_{AB}\right|_{\NB\delta C,r^0}
 =\kappa_g\sqrt q\,\NB^{AB}\delta C_{AB}.
 \label{eq:cylinderShear}
\end{equation}
This fixes the relative sign of the radiative currents. A comparison with the action responses at null infinity~\mbox{\cite{HartongEtAl:2025BoundaryEMT,Hartong:2026emn}} must still vary the counterterms, the joint areas and the two independent parts of the sphere metric.

For the tracefree variation there is a further choice. One must transport a tracefree shear as the metric used to define its trace changes. In local Beltrami coordinates $s^\alpha=(\mu,\bar\mu)$ for the conformal class~\mbox{\cite{BaulieuWetzstein:2023,XuChu:2026MetricCompletion}}, the metric block of Eq.~\eqref{eq:finiteBrownYorkPotential} alone gives $\Pmetric_{AB}\partial_\alpha\qtilde^{AB}$ with $\Pmetric_{AB}=-2\kappa_g\int\Kmetric_{AB}\,\dd u$. We can test whether this is the whole momentum by keeping the radiative components fixed in an orthonormal frame.

Write $Q=(q_{AB})$ and choose a time-independent coframe $E_{\rm fr}$ such that $Q=E_{\rm fr}^{\mathsf T}E_{\rm fr}$. Let $\mathsf c,\mathsf n$ be the frame components of $C,\NB$, respectively. Define $A=\delta E_{\rm fr} E_{\rm fr}^{-1}$, $\omega=(A-A^{\mathsf T})/2$ and $\mathscr D\mathsf c=\delta\mathsf c-[\omega,\mathsf c]$. At fixed determinant the symmetric part of $A$ is tracefree. Its anticommutator with $\mathsf c$ is pure trace in two dimensions and drops out against $\mathsf n$. With $X^{AB}=\sqrt q\,C^{AB}$ this gives
\begin{equation*}
 \NB_{AB}\delta X^{AB}=\sqrt q\,\operatorname{tr}(\mathsf n\mathscr D\mathsf c).
\end{equation*}
Holding the frame components fixed therefore adds $-\kappa_g\sqrt q\int\operatorname{tr}(\mathsf n[\omega_\alpha,\mathsf c])\,\dd u$ to the metric momentum. Even a frame in which $\omega$ vanishes at the reference point can affect a second variation. With curvature $\mathscr F=\delta\omega-\omega\wedge\omega$ one has $\mathscr D^2\mathsf c=-[\mathscr F,\mathsf c]$, so that
\begin{equation}
\begin{aligned}
 \frac{\delta\NB_{AB}\wedge\delta X^{AB}}{\sqrt q}
 &=\operatorname{tr}(\mathscr D\mathsf n\wedge\mathscr D\mathsf c)
 \\&\quad -\operatorname{tr}(\mathsf n[\mathscr F,\mathsf c]).
\end{aligned}
\label{eq:beltramiFrameCurvature}
\end{equation}
For instance take $Q=I_2$, $E_{\rm fr}=Q^{1/2}$, $h_1=\operatorname{diag}(1,-1)$ and $h_2$ with unit off-diagonal entries and zero diagonal. The identity $\delta A=A\wedge A$ gives $\mathscr F(h_1,h_2)=[h_1,h_2]/4$. For $\mathsf c=h_1$ and $\mathsf n=h_2$ the curvature term equals $2$. This local test precedes the constraints and quotient needed for reduced brackets~\cite{Campiglia:2024pbn}. On the sphere no complex structure moduli survive the quotient by angular diffeomorphisms.

A comparison with a celestial observable also requires a choice of state. In the anti-de Sitter correspondence the state and boundary action enter the definition of source derivatives~\mbox{\cite{Maldacena:1997re,Gubser:1998bc,Witten:1998qj}}. Finite subtractions and Weyl variations enter through holographic renormalization and local renormalization group identities~\mbox{\cite{Henningson:1998gx,deBoer:1999tgo,deHaro:2000xn,Papadimitriou:2004ap,Osborn:1991gm}}. Related proposals obtain mixed boundary conditions from a flow in the boundary description~\cite{SheikhJabbari:2026rg}. Here the slab calculation provides a necessary condition for a proposed action and state.

One test is provided by the Schwarzschild subtraction in Eq.~\eqref{eq:coulombicPrimitive}. The source space matters even when all fluxes vanish. For a map $Q(s)$ from sources to metrics, the second derivative of the restricted action in the direction $h$ contains the term $\langle S',Q''(h,h)\rangle$. The area constraint multiplies the round Hessian by three in Eq.~\eqref{eq:coulombicShapeHessian}. For example the ambient Legendre transform $S_{m_\star}-\int dA_\gamma\,\varpi\phi$ at $\varpi=a_g\ee^{-\phi}$ is
\begin{equation*}
 \sphint\{a_g-\varpi+\varpi\log(\varpi/a_g)\}.
\end{equation*}
Its reference Hessian is $a_g^{-1}$. Transforming after imposing the area and center constraints gives $(3a_g)^{-1}$ on the allowed modes. Comparing kernels computed in these two orders would give a discrepancy even with identical boundary currents.

In a conformal basis, amplitudes are expressed in terms of insertions on the celestial sphere~\mbox{\cite{Pasterski:2016qvg,Pasterski:2017kqt,Pasterski:2021rjz,Raclariu:2021zjz,Pasterski:2021raf}}. Soft insertions and celestial stress tensors have been studied at tree and loop order~\mbox{\cite{Kapec:2014opa,Kapec:2016jld,Donnay:2018neh,He:2017fsb,Donnay:2020lur}}. The Carrollian description retains a time argument in relating these insertions to scattering~\mbox{\cite{Donnay:2022aba,Donnay:2022wvx,Bagchi:2023cen,Mason:2023mti,Liu:2024llk,Nguyen:2025zhg,Kulkarni:2025qcx}}.

For scattering, the comparison of soft insertions with metric derivatives requires a rule for transporting the hard state. For Einstein gravity at tree level and specified primary-source transport, Xu and Chu showed that each completed order of the opposite-helicity soft limits reproduces the same reference metric Hessian~\cite{XuChu:2026MetricCompletion}. A pure metric functional remains undetermined by such a comparison. This freedom also enters effective descriptions of superrotation modes~\cite{Nguyen:2020hot}. A mixed derivative with respect to the metric and a hard source eliminates any pure metric subtraction. Its comparison with Eq.~\eqref{eq:mixed} still requires a map from that hard source to a variation of the radiation and a specification of the other faces of the region. In particular, choosing the transport $\varphi=\phi$ makes the test in Eq.~\eqref{eq:twoScales} insensitive to the timing variations that it detects at fixed $\varphi$.

\section{Discussion}\label{sec:discussion}

The time of emission affects the scale momentum through the mass that remains on the slab while the radiation passes. The first moment of the squared News already appeared in an asymptotic area momentum~\cite{Sudhakar:2023uan}, and the first higher memory balance law relates it to angular flux and integrated shear~\mbox{\cite{Grant:2021hga,Siddhant:2024nft,Siddhant:2026vhq}}. The finite interval lets us decide what information those relations leave undetermined. For prescribed displacement memory and fluence, the angular equation leaves the whole interior of the centroid band accessible. With zero displacement memory we can further make any prescribed finite set of polynomial moments of the tensor News vanish while the centroid varies between the cuts. The center-of-mass memory with its null contribution subtracted still detects the higher harmonics of the energy moment.

The scale variation makes this freedom a test of the variational problem. At fixed dressed waveform the mixed pairing in Eq.~\eqref{eq:mixed} survives every corner constructed from the matched fields. If one readjusts the waveform to the changing metric, the radiative part of the two-form can cancel that pairing exactly. This dependence on what is held fixed also explains why the momentum at fixed Bondi time and the response at fixed clock readings have different first moments.

The flat-spacetime calculation separates a second source of nonintegrability. For fixed constant cuts a shear corner removes the vacuum curl, whose angular kernel on the zero-offset section is the supertranslation kernel of Barnich and Troessaert~\cite{Barnich:2011mi}. A nonconstant difference of squared cut times leaves a further term. Its dependence on the derivatives of the embeddings is explicit in Eq.~\eqref{eq:graphCorner}. Testing the vacuum prescription only on symmetric constant cuts would miss both the effect of a shear offset and the effect of a tilted midpoint.

The remaining question is which timing variations extend to a chosen physical phase space. Higher radial coefficients, data on caps, or global scattering conditions could carry information absent from the leading constraints. One can test a proposed extension by imposing its extra conditions on $V_k$ and determining which functions $k$ survive. If it also retains independent scale variations, Eq.~\eqref{eq:mixed} gives the part of the boundary symplectic form that the remaining faces must supply with opposite sign.

\section*{Data Availability}
This study is theoretical. No data were generated or analyzed.

\section*{AI Disclosure}
During preparation of this manuscript, ChatGPT-6-Astra was used for language editing, literature organization and algebraic cross-checks. It was also used to simulate peer review and identify potential weaknesses in the manuscript.

\bibliography{reference}
\end{document}